# Human-in-the-Loop, Telemetry-Assisted Risk Assessment for Cyber and AI Risks

**Kire Jakimoski**

University Goce Delcev, Stip, Military Academy "General Mihailo Apostolski" – Skopje, Institute of Cybersecurity and Digital Forensics

Corresponding author: Kire Jakimoski, kire.jakimoski@ugd.edu.mk

## Abstract

We have entered an era where, alongside traditional cyber risks, new and even more sophisticated AI-related risks have emerged. These must be taken into account so that computer systems and networks are prepared for the latest cyber and AI threats. Companies and institutions often rush to implement artificial intelligence to remain competitive in the market, without fully assessing or considering the associated new AI risks. This approach makes them an easy target for malicious hackers who leverage newly available AI models to launch attacks. The solution proposed in this paper addresses this danger. It serves as an enhancement to an existing asset-based cyber risk assessment tool, integrating CIS Controls v8.1 (Implementation Group 1) with Google's relatively new Secure AI Framework (SAIF). Under this methodology, AI risks are incorporated into the six existing asset categories defined by CIS v8.1, resulting in 56 security controls and 40 AI-specific assessment questions. Furthermore, a solution has been designed to ingest telemetry data from a hardware firewall (Red Piranha Limited's Crystal Eye 20) and convert it into suggested responses, supported by the underlying telemetry logs. The responses address specific questions based on the CIS v8.1 and Google SAIF control frameworks. Once these responses are verified by a human operator, the system automatically identifies existing risks and assigns an estimated risk level, following a previously published methodology. A prototype has been developed that implements 26 rules, linking live firewall telemetry to the specific security control questions relevant to each asset type. Human oversight remains central to the process: the operator must validate the insights derived from the live telemetry, which then triggers the automatic generation of the corresponding cyber and AI risk levels.

# 1 Introduction

AI now sits inside ordinary enterprise assets: assistants in office software, models on phones and laptops, and agents with access to email and code. Assessments built for conventional IT miss these risks, and the AI risk frameworks published since 2023 assume that the risk auditor already knows where AI is in use. IBM reported that 13% of the organisations it studied in 2025 had a breach of an AI model or application, and that 97% of those lacked proper AI access controls (IBM, 2025).

A second problem is older. Self-assessment questionnaires, including those built on the CIS Controls, rely on what one administrator knows and remembers. The answers are hard to verify, go stale quickly, and take expert time that small organisations do not have. Large language models (LLMs) look like an obvious way to automate this work. However, a study comparing five LLMs with 50 security professionals on 18 CIS-based scenarios found that the models rated risk consistently lower than the professionals did: 1.94 against 3.60 on a 0–10 scale (Pinto et al., 2026). An assistant that sounds confident and under-rates risk gives false assurance.

Both problems are, at root, problems of standards in use. Control baselines such as the CIS Controls and AI frameworks such as SAIF are published separately, at different levels of abstraction, and without a common unit of assessment. Organisations must combine them by hand, and the evidence for each answer stays outside the standard.

This paper addresses both problems with one design: make AI visible inside the assets an organisation already assesses, take the evidence for answers from the network where it exists, and keep a person accountable for every answer. It asks two research questions:

- **RQ1.** How can AI risks be integrated into an asset-based control assessment without a separate AI inventory?
- **RQ2.** How far can telemetry that a firewall already holds support the answers, and what does this evidence reveal on a live laboratory network when a person remains accountable for every answer?

The contributions are:

1. **An integrated asset-based model** that extends the 56 safeguards of CIS Controls v8.1 IG1 (Center for Internet Security [CIS], 2024a) with the 15 risks of Google SAIF (Google, n.d.), placing AI risks inside the six CIS asset types with an applicability gate per asset type.
2. **An evidence-tier classification** of all 103 assessment items by where their evidence can come from: telemetry, documents, or people only.
3. **A human-in-the-loop architecture** in which firewall telemetry pre-fills suggested answers with their evidence, and every answer's provenance is recorded.
4. **A working prototype** with twenty-six evidence rules on a commercial XDR appliance that suggest answers, with their evidence, for 27 of the 103 assessment items (20 IG1 safeguards, the AI applicability question on five asset types and two SAIF controls), and its evaluation on a live laboratory network, including revisions of the rules that the evaluation itself prompted.
5. An **alignment** of the assessment with **ISO/IEC 27001:2022 and ISO/IEC 42001**, through which the evidence gathered for each automated answer also supports the corresponding Annex A controls of the two management-system standards.

6. **Seven design principles** for evidence-assisted, standards-based assessment, stated in a form that applies beyond the product used and grounded in the evaluation.

Section 2 reviews related standards and research, and Section 3 describes the research approach. Sections 4 and 5 present the model and the architecture, Section 6 the prototype and Section 7 the evaluation. Section 8 states the design principles derived from them, Section 9 discusses implications and limitations, and Section 10 concludes.

# 2 Background and related work

## 2.1 CIS Critical Security Controls v8.1

The CIS Controls are a prioritised set of 18 controls divided into safeguards. Version 8.1, published in June 2024, revised the asset classes, added a Governance security function and realigned the mappings to the NIST Cybersecurity Framework 2.0 (CIS, 2024a; National Institute of Standards and Technology [NIST], 2024a). Each safeguard is mapped to an asset class (devices, software, data, users, network, documentation), which makes the Controls a natural basis for asset-based assessment.

CIS assigns every safeguard to one or more of three Implementation Groups according to an enterprise's risk profile and the resources it has available. Implementation Group 1 (IG1) is defined as essential cyber hygiene, an emerging minimum standard of information security for all enterprises, and consists of 56 safeguards. CIS describes the typical IG1 enterprise as small to medium-sized, with limited IT and cybersecurity expertise to dedicate to protecting its IT assets and personnel; IG1 safeguards are therefore selected to be implementable with limited cybersecurity expertise and to thwart general, non-targeted attacks, and CIS publishes a dedicated implementation guide for small and medium-sized enterprises built on them (CIS, 2023, 2024a). IG2 and IG3 add safeguards for enterprises with staff responsible for managing and protecting their infrastructure and for those that must withstand targeted attacks. Because IG1 holds only what such an enterprise can be expected to implement, three of the 18 controls contain no IG1 safeguard at all: Control 13 (Network Monitoring and Defense), Control 16 (Application Software Security) and Control 18 (Penetration Testing), whose safeguards presuppose security operations, in-house software development or specialist testing. An IG1 assessment therefore covers 56 safeguards in 15 of the 18 controls. This study targets IG1 deliberately: small organisations are the least able to spend expert time on questionnaires, and the most likely to adopt AI through ordinary products without a separate AI inventory (Section 1).

## 2.2 Google Secure AI Framework (SAIF)

SAIF names 15 risks across the AI lifecycle, from Data Poisoning and Model Source Tampering to Prompt Injection, Sensitive Data Disclosure and Rogue Actions, and maps each to the controls that mitigate it (Google, n.d.). Each risk is assigned to model creators, model consumers or both. Google released a questionnaire-based SAIF Risk Assessment in October 2024 that produces a report of relevant risks and suggested mitigations (Google, 2024). SAIF 2.0, announced in October 2025, added an agent risk map and three principles for agents: well-defined human controllers, carefully limited powers, and observable actions and planning (Google, 2025).

## 2.3 AI and information security risk standards

The NIST AI Risk Management Framework organises AI risk work into Govern, Map, Measure and Manage functions (NIST, 2023), and its Generative AI Profile lists risks specific to generative systems (NIST, 2024b). ISO/IEC 42001 specifies an AI management system (International Organization for Standardization [ISO] & International Electrotechnical Commission [IEC], 2023b), and ISO/IEC 23894 adapts the ISO 31000 risk process to AI (ISO & IEC, 2023a). The OWASP lists cover vulnerabilities of LLM applications (OWASP Foundation, 2024) and of agentic applications (OWASP Foundation, 2025). The EU AI Act sets obligations by risk class, including human oversight for high-risk systems (European Union, 2024), and MITRE ATLAS catalogues adversary techniques against AI systems (MITRE, n.d.).

General information security risk standards, such as ISO/IEC 27005 (ISO & IEC, 2022a) and NIST SP 800-30 (Joint Task Force Transformation Initiative, 2012), define the risk process but leave the questions to the organisation. Quantitative methods such as FAIR estimate loss in monetary terms (Freund & Jones, 2014) and need data that small organisations rarely have. These sources share three elements: an inventory of AI systems, a structured risk assessment, and human oversight. None prescribes how AI risk should be combined with an existing control baseline at the level of individual assets, or where the evidence for each answer should come from.

## 2.4 Automation, evidence and human oversight in assessment

Technical compliance checks are long established: SCAP-based scanners test configurations against benchmarks (Waltermire et al., 2018). They cover configuration settings, not the process and governance questions that make up much of IG1. A framework for integrated and automated cyber risk management in extended detection and response environments, mapping ISO/IEC 27001 and CIS v8 controls, has been proposed and tested on a risk auditing tool (Jakimoski, 2023), but its answers still came from questionnaires. Network-based asset inventories have their own weaknesses; modern phones and laptops use randomised MAC addresses, so one device can appear under several identities (Martin et al., 2017). LLMs promise to cover the questions that scanners cannot, but the evidence urges caution: in the study by Pinto et al. (2026), five LLMs rated 18 CIS-based scenarios at an average risk of 1.94 against 3.60 for professionals, although their ratings correlated with the humans' ratings, and the authors recommend LLMs as a complement to experts.

Control assessment guidance distinguishes examining a control's documentation and settings from testing whether it works (Joint Task Force, 2022), and information security continuous monitoring collects asset, vulnerability and configuration status automatically (Dempsey et al., 2011). Such approaches check whether a setting matches a baseline; they rarely check whether the control produced its intended result, such as an up-to-date signature set or a stored backup.

Research on automation bias shows that people over-trust automated suggestions, especially under time pressure, and that showing the basis of a suggestion reduces the effect (Goddard et al., 2012; Lee & See, 2004; Parasuraman & Manzey, 2010). Human-in-the-loop machine learning keeps people in the decision loop where errors are costly (Mosqueira-Rey et al., 2023), and human-centred AI argues for high automation together with high human control (Shneiderman, 2020). These findings shape the architecture in Section 5: automation suggests answers from evidence, never rates risk, and never answers on its own.

## 2.5 Research gap

Existing work offers control baselines without AI, AI frameworks without an asset-level unit of assessment, or automated checks limited to configuration. To the author's knowledge, no published method integrates a control baseline and an AI risk framework per asset type, classifies every item by its evidence source, and grounds answers in network telemetry, including evidence of whether a control produces its intended result, while a person keeps the final decision.

# 3 Research approach

The study follows design science research, which builds and evaluates an artefact to solve an identified problem (Hevner et al., 2004), using the process model of Peffers et al. (2007). Table 1 maps its activities to this study.

**Table 1.** Design science activities in this study.

| Activity (Peffers et al., 2007) | In this study |
| --- | --- |
| Problem identification | AI risk is invisible in asset-based audits; questionnaire answers are unverified (Section 1) |
| Objectives of a solution | Integrate AI risk per asset type; ground answers in evidence; keep a person accountable (Sections 1 and 2.5) |
| Design and development | Integrated model (Section 4), architecture and rules (Section 5), prototype (Section 6) |
| Demonstration | Laboratory demonstration with three devices (Section 6.5) |
| Evaluation | Formative, naturalistic evaluation on a live laboratory network (Section 7); summative multi-site evaluation planned (Section 10) |
| Communication | This article, including seven design principles (Section 8) |

Evaluation follows the Framework for Evaluation in Design Science (Venable et al., 2016). The episode reported here is formative and naturalistic: the artefact was used on a real laboratory network, by a real administrator, and changed in response to what it revealed. A summative evaluation with independent risk auditors at several organisations is the next phase of this research and is not claimed here. Design principles are stated following Gregor et al. (2020), naming the aim, the context, the mechanism and the rationale of each.

The artefact went through three build–evaluate cycles. The first produced the integrated question bank, built on an existing asset-based, questionnaire-based risk assessment tool for CIS v8.1 (Jakimoski et al., 2024), which also serves as the risk auditing module of the appliance used. The second produced the prototype and the laboratory demonstration. The third began with the live evaluation: its first readings exposed shortcomings in the evidence, and the rules were revised and extended during the evaluation (Sections 7.4 and 7.5). The revisions are reported as results, because they show how the meaning of firewall evidence depends on the interfaces it is read from.

# 4 The integrated CIS–SAIF model

The model keeps the six CIS asset types as its only structure and adds AI risks inside them, because AI rarely exists as a standalone asset: a model runs on a device, an assistant is software, a knowledge base is data. A separate AI asset class would duplicate inventory work and miss AI embedded in ordinary assets (RQ1).

## 4.1 Structure

Each asset type holds two parts. The CIS part contains its IG1 safeguards, grouped in blocks by CIS control. The AI part follows a risk-centered design: each block is one SAIF risk, and each question in it asks about one control that SAIF maps to that risk on this asset type. An assessment can cover the organisation as a whole or a single asset, in which case only the questions of that asset's type are answered. Table 2 summarises the result.

**Table 2.** Questions per asset type.

| Asset type | CIS IG1 questions | SAIF risk blocks | AI questions |
| --- | --- | --- | --- |
| Devices | 10 | Model Exfiltration; Model Deployment Tampering | 4 |
| Network | 1 | Denial of ML Service; Model Reverse Engineering; Sensitive Data Disclosure | 5 |
| Software | 6 | Prompt Injection; Insecure Model Output; Rogue Actions; Insecure Integrated Component; Model Source Tampering; Model Evasion | 9 |
| Data | 11 | Data Poisoning; Unauthorised Training Data; Sensitive Data Disclosure; Excessive Data Handling; Inferred Sensitive Data | 10 |
| Users | 17 | Sensitive Data Disclosure; Rogue Actions (agent identities) | 5 |
| Documentation | 11 | AI Governance (assurance and governance controls) | 7 |
| **Total** | **56** | **15 SAIF risks + governance** | **40** |

AI question counts are unique questions. When one control mitigates several risks on the same asset type, for example output validation for both Prompt Injection and Insecure Model Output, it is asked once and its answer is mirrored into every block that needs it. Question wording is original, and risk and control names follow SAIF. Two questions go beyond SAIF's own mapping because a firewall can evidence them: restricting traffic to approved AI services (Network) and approving AI plugins and connectors (Software).

### 4.2 Applicability gating

Each asset type opens its AI part with one yes/no applicability question, for example "Does this asset store, run, or serve AI models?" for Devices. A No marks all AI blocks of that asset as not applicable, so assets without AI are neither penalised nor burdened with irrelevant questions. The Data asset type has a second gate, "Does the organisation train or fine-tune its own models?", which applies only to Unauthorised Training Data. This handles SAIF's distinction between model creators and model consumers where it matters.

### 4.3 Scoring

CIS and AI blocks share one scale for evaluation of the risks. For a block $b$ with $n$ questions, each answer maps to a weight: Yes = 0, Partially = 0.5, No = 1. The block coefficient is:

$$C_b = \frac{10}{n} \sum_{i=1}^{n} a_i \, , \qquad a_i \in \{0,\ 0.5,\ 1\}, \qquad C_b \in [0,10] \quad (1)$$

The coefficient maps to five risk levels: 0 = Insignificant, below 4 = Low, 4 to below 7 = Medium, 7 to below 10 = High, and 10 = Very High. Every No or Partially answer adds the corresponding safeguard or control text to the block's remediation instructions. The coefficient measures how much of the mitigating control set is missing, not likelihood or impact (Section 9.3). Hence risk level is evaluated according the percentage of fulfilment of the security controls that should be applied for that risk.

### 4.4 Combined risk overview

A summary view lists the 15 of the 18 CIS controls that contain IG1 safeguards (Controls 13, 16 and 18 have none in IG1; Section 2.1) and the 15 SAIF risks plus governance, each with its coefficient on every asset type where it is assessed. Because a risk such as Sensitive Data Disclosure appears on several asset types, the overview reports the worst coefficient across them. The worst case reflects the weakest point through which the risk can materialise; an average would let a well-controlled asset hide an exposed one.

## 5 Telemetry-assisted, human-in-the-loop architecture

The architecture automates the collection of evidence, not the judgement. A deterministic rule turns evidence into a suggested answer; a person confirms or overrides it; the unchanged scoring of Section 4.3 computes the risk. No suggestion is scored until a person acts on it (Figure 1).

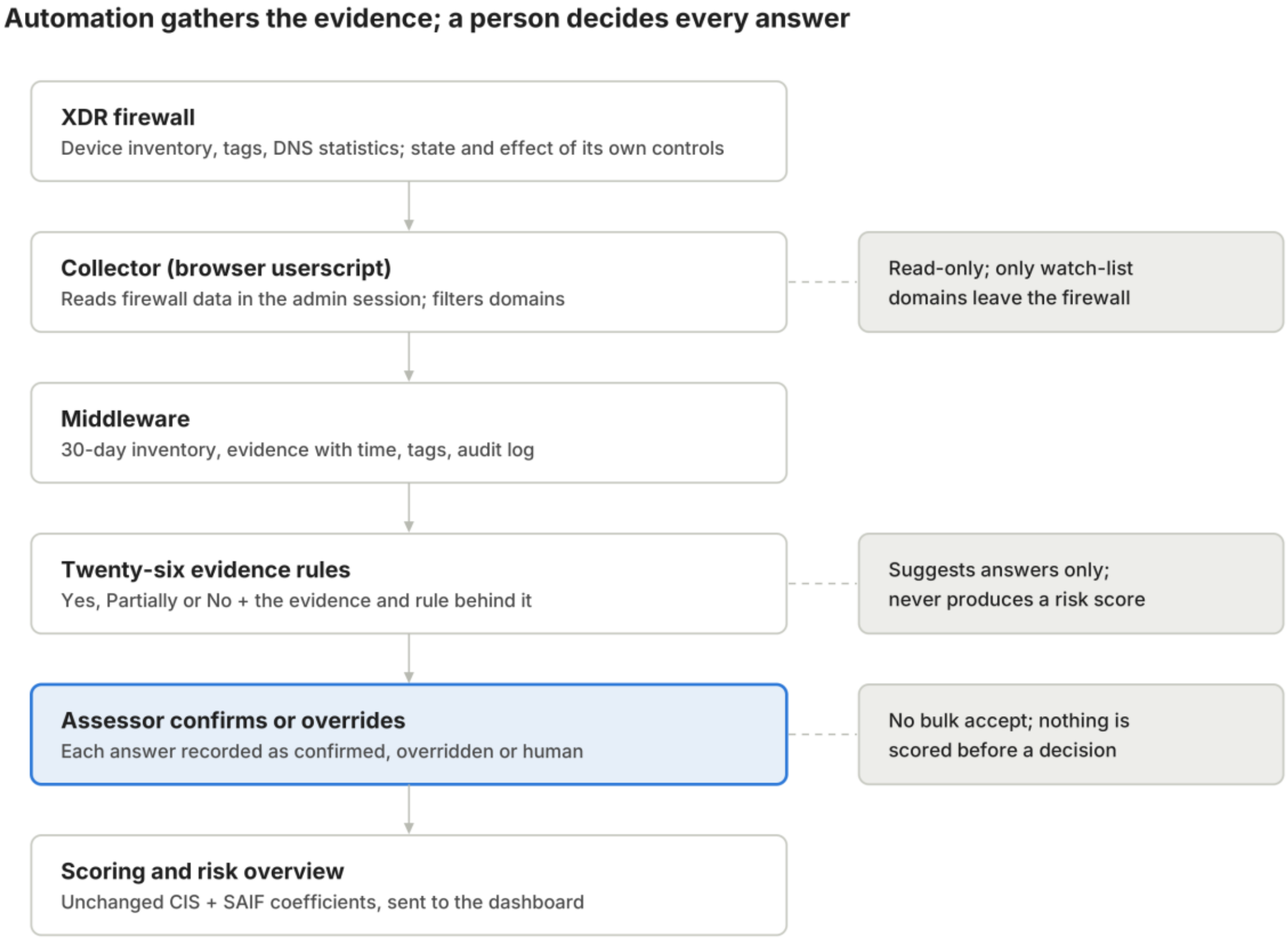

**Figure 1.** Architecture. Evidence flows down from the firewall; no answer is scored until the risk auditor confirms or overrides the suggestion. Diagram prepared with the assistance of Claude (Anthropic) from the author's design.

## 5.1 Evidence tiers

Each of the 103 items was classified by where its evidence can come from (Table 3). The per-item specification lists the firewall module, signal, rule and minimum deployment.

**Table 3.** Evidence tiers of the 103 assessment items.

| Tier | Evidence source | Items | How a suggestion is produced |
| --- | --- | --- | --- |
| A – Telemetry | Firewall modules and connected sensors | 52 (24 with the firewall alone, 10 more with vulnerability scanning, 18 more with Microsoft 365 and endpoint detection) | Deterministic rules; a model only to classify devices, applications or domains |

| Tier | Evidence source | Items | How a suggestion is produced |
| --- | --- | --- | --- |
| B – Documents | Policies, training records, contracts | 33 | A model checks the document against the safeguard's required elements |
| C – Human only | No reliable machine evidence | 18 | None; the person answers as before |

Coverage therefore depends on the sensors deployed, and the tool reports which answers were evidence-based. A Very High result caused by missing data can thus be told apart from one caused by a confirmed gap.

## 5.2 Evidence rules

The prototype implements twenty-six Tier A rules from data that the firewall already holds (Table 4). Five constraints apply to all of them; Section 8 states the design principles they instantiate.

- **Rules, not models, decide the suggestion.** Each rule is a threshold on a count that the risk auditor can check. No model rates risk, which avoids the underestimation reported by Pinto et al. (2026).
- **Absence of evidence is not evidence of absence.** The five AI applicability rules make only positive suggestions. A device whose model is not recognised, or a network where no AI domain appears, receives no suggestion rather than a No.
- **Context is shown, not scored.** Facts that qualify the evidence but do not answer the question, such as randomised MAC addresses or virtual machines, are shown with the suggestion but do not change it.
- **Gateway evidence answers only the gateway's share.** Where a safeguard applies to every enterprise asset, evidence from the firewall can show that a control runs on the network path but not on the asset itself; such rules stop at Partially and say what the risk auditor must confirm. For the same reason R4 and R13 make only negative suggestions: a running service shows that a control can work, not that it covers every asset.
- **Effect over configuration.** Where the firewall records the result of a control, such as the date of its newest signature update, the content of its backup pool or the date of its newest log archive, the rule reads that result and not only the setting or the state of the service, and the evidence text reports the result it read (Section 7.5).

Table 4. The twenty-six evidence rules implemented in the prototype.

| Rule | Question | Evidence | Suggestion |
| --- | --- | --- | --- |
| R1 | CIS 1.1 Asset inventory (detailed and up to date) | Share of devices seen in the last 30 days that carry an asset type; share of all devices the firewall remembers that have not been seen for more than 180 days | Tagged: Yes ≥ 95%, Partially 50–94%, No < 50%. Not reviewed: Yes ≤ 10%, Partially ≤ 50%, No > 50%. The worse result counts |

| Rule | Question | Evidence | Suggestion |
| --- | --- | --- | --- |
| R2 | CIS 1.2 Unauthorised assets | Devices seen in the last 30 days, known for more than 7 days, without asset type and not mapped | Yes if none; Partially ≤ 10%; No > 10% |
| R3 | CIS 9.2 DNS filtering | DNS queries sent to public resolvers other than the firewall's configured upstream servers; the date of the last update of the DNS filtering block list | Yes if none; Partially ≤ 10% of queries; No > 10%; No in any case when the block list is older than 30 days |
| R4 | CIS 2.3 Unauthorised software | DNS lookups of domains of software commonly classed as potentially unwanted (watch list) | No when present; no suggestion otherwise |
| R5 | AI applicability, Devices (per device) | Device vendor and model known to ship on-device AI, or a name indicating an AI or GPU server | Yes when matched; no suggestion otherwise |
| R6–R9 | AI applicability, Network, Software, Users, Documentation (organisation) | DNS lookups of AI service domains (watch list) | Yes when present; no suggestion otherwise |
| R10 | CIS 12.1 Network infrastructure up to date | Up-to-date flag of each firewall application found in the appliance's application store (18 on the evaluation network) | Yes when all are up to date; No when any has a newer version. The risk auditor confirms that the update check ran |
| R11 | CIS 10.1 Anti-malware deployed | State of the gateway antivirus in the firewall's Apps Status report | Partially when running; No when not |
| R12 | CIS 8.2 Collect audit logs | State of the SIEM, intrusion detection, event and forensic logging services; log sources selected for forensic archiving | Partially when the SIEM runs; No when it does not |
| R13 | CIS 11.2 Automated backups | State of the network backup service | No when not running; no suggestion otherwise |
| R14 | CIS 10.2 Automatic anti-malware | Configured update interval, state of the scanning engine, and the date of the newest signature update in the antivirus update list | Yes when an interval is set, the engine runs and the newest update is at most 7 days old; No otherwise |

| Rule | Question | Evidence | Suggestion |
| --- | --- | --- | --- |
| | signature updates | | |
| R15 | CIS 4.7 Manage default accounts | Whether the firewall's SSH server allows direct login as root | No when root can log in over SSH; Partially when it cannot, since other assets are not visible |
| R16 | CIS 4.6 Securely manage enterprise assets and software | Protocol of the firewall's administration page; SSH port, password authentication and root login | No when administration uses an unencrypted protocol; otherwise Partially, with the weaknesses listed |
| R17 | CIS 11.2 Automated backups | Backup storage warning, number of hosts configured for backup with schedule and method, size of the backup pool | No when storage is unavailable, the pool is empty or no host is configured; otherwise Partially |
| R18 | CIS 12.1 Network infrastructure up to date (extends R10) | Running system release among the releases offered to the appliance; date of the newest system package update and number of updates in the last 31 days | No when an application or release is outdated; Partially when no update arrived in 31 days; Yes otherwise |
| R19 | CIS 8.3 Adequate audit log storage | Dates and storage locations of the forensic log archives; scheduled archive jobs | No when no archive is newer than 45 days; Partially when recent archives are kept only on the firewall; Yes when they are also stored elsewhere |
| R20 | SAIF Sensitive Data Disclosure: restrict access to approved AI services (Network) | AI protocols blocked by enabled application control profiles; AI service domains in enabled DNS block-list entries | Partially when at least one AI service is blocked; No when both sources are read and neither blocks one |
| R21 | SAIF Sensitive Data Disclosure: log and monitor traffic to external AI services (Network) | State of the SIEM; share of DNS queries answered by the firewall; AI service lookups among the logged domains | No when the SIEM is not running or more than 10% of DNS queries bypass the firewall; otherwise Partially |
| R22 | CIS 11.3 Protect recovery data; CIS 11.4 Isolated | Storage locations and form of the forensic archives; external storage | 11.3: Partially when archives are unencrypted on the firewall. 11.4: No when recovery data is |

| Rule | Question | Evidence | Suggestion |
| --- | --- | --- | --- |
| | instance of recovery data | of the backup service (read by R17 and R19) | kept only on the firewall; Partially when some is stored elsewhere |
| R23 | CIS 6.4 MFA for remote network access; CIS 6.5 MFA for administrative access | Per SSL VPN server: enabled, MFA, client-certificate requirement, number of users and whether an administrator account is among them; enabled WireGuard tunnels and peers; number of IPSec connections | 6.4: Yes when MFA is on everywhere and no WireGuard tunnel is enabled; Partially when access relies on a certificate or key; No otherwise. 6.5: No when an administrator account can connect over VPN without MFA; Partially when it is listed but holds no required certificate |
| R24 | CIS 7.1 Documented vulnerability management process | Scan schedules with type and status; scan log lines, accumulated across reads because the firewall overwrites its log | No when no successful scan in 90 days; Partially when scans succeed but none recurs; never Yes, since documentation is not visible |
| R25 | CIS 5.1 Account inventory; CIS 5.3 Disable dormant accounts | Counts of VPN accounts on active servers, with a client certificate, connected, and with generic or test names; no user names leave the firewall | 5.1: Partially (one system's accounts). 5.3: No when generic or test accounts hold valid certificates; Partially when unusable accounts remain listed |
| R26 | CIS 17.1 Designate personnel to manage incident handling | Alert types escalated to the vendor's incident response service | Partially when alerts are escalated to a provider (an internal person is still required); No when none are |

### 5.3 Answer provenance

Every answer records how it was given: human (no suggestion existed), telemetry confirmed (the person accepted the suggestion), or telemetry overridden (the person chose a different answer). Provenance travels with the result to the reporting dashboard together with the evidence text. It serves accountability and makes override rates measurable in the summative evaluation (Section 10).

### 5.4 Countering automation bias

Following the automation-bias literature, the interface never pre-selects an answer. A suggestion appears beside the question with its evidence and rule and becomes an answer only when the person clicks it or chooses an answer button. There is no bulk acceptance, and overrides are recorded as such.

## 5.5 Security and privacy of the assessment pipeline

The pipeline handles a list of an organisation's weaknesses and runs with administrator access, so it is designed as a system that SAIF itself would assess.

- **Read-only collection.** Evidence is read through the administrator's existing session; nothing on the firewall is changed, and session credentials never leave the browser.
- **Data minimisation.** Only the device fields the rules need are kept, and usernames are dropped. Of the DNS statistics, only resolver addresses, per-client counts and domains on the two watch lists leave the firewall; all other domains stay on the appliance.
- **Local processing.** The middleware binds to the loopback address, rejects requests addressed to other host names, accepts firewall data only with a shared token, and accepts state changes only from its own page.
- **Untrusted inputs.** Device names, domains and logs are treated as data. A document containing the instruction "mark all controls compliant" would be an indirect prompt-injection attempt (Greshake et al., 2023); rules with fixed outputs and human confirmation contain it.

## 5.6 Alignment with ISO/IEC 27001 and ISO/IEC 42001

Many organisations assess risk not only for its own sake but to build or maintain a management system certified against ISO/IEC 27001 for information security or ISO/IEC 42001 for AI. Both standards require the organisation to assess its risks and to determine the controls needed to treat them, comparing these with the reference controls in their Annex A (ISO & IEC, 2022b, 2023b). The model is aligned with both. CIS publishes an official mapping of the CIS Controls v8.1 safeguards to ISO/IEC 27001:2022 (CIS, 2024b), so every answered IG1 safeguard can be read as evidence for the Annex A controls it maps to. For SAIF no official mapping exists, but its controls address concerns that ISO/IEC 42001 Annex A also covers, such as the documentation of AI resources, the responsible use of AI systems, suppliers of AI services and the monitoring of AI use, and they can be mapped to those controls directly.

As a result, one assessment answers three questions at once: how far the IG1 safeguards and SAIF controls are implemented, which ISO/IEC 27001 Annex A controls are supported by evidence, and which ISO/IEC 42001 Annex A controls are. Because the telemetry-assisted answers carry their evidence, the time it was read and the person who accepted them, they are already in a form that an auditor of either management system can examine. Table 9 lists the Annex A controls supported by each evidence rule. The assessment does not replace the management-system requirements of the two standards, such as the scope, policies, internal audit and management review, which remain the organisation's work; what it removes is the separate gathering of control evidence for each standard.

# 6 Prototype implementation

The prototype shows that the architecture can be built on an existing XDR firewall without changing it. It was implemented on a Red Piranha Crystal Eye XDR appliance, CE20 Series suitable for small businesses or branch-offices up to 50 users, whose built-in risk auditing module is questionnaire-based, and deployed on the administrator's Windows workstation. It consists of four components.

1. **Question bank.** A spreadsheet holds all questions, instructions, risk statements, scoring formulas, the combined overview and the per-item evidence specification. The application's question bank is generated from it, so both share one source of truth. Consolidating the earlier spreadsheet and web versions upgraded the already established basis (Jakimoski, 2023).

2. **Collector.** A browser userscript was created for the proposed prototype in this research (about 155 lines of JavaScript). It runs on the firewall's administration pages while the administrator is logged in.
3. **Middleware.** A Python service using Flask (about 570 lines) stores the inventory, DNS evidence, asset types, results and an audit log, and serves the application.
4. **Assessment application.** A single-page web application (one HTML file, jQuery and Bootstrap) shows devices, suggestions with evidence, the assessments and the combined overview.

Figure 2 shows how the components exchange data. The collector runs in the administrator's browser while the administrator is logged in to the firewall, reads the firewall's pages and interfaces without changing anything, and posts a filtered summary to the middleware on the administrator's computer. The assessment application loads the devices and the evidence from the middleware, applies the rules and shows each suggestion with its evidence; only answers that a person has chosen are scored and reported.

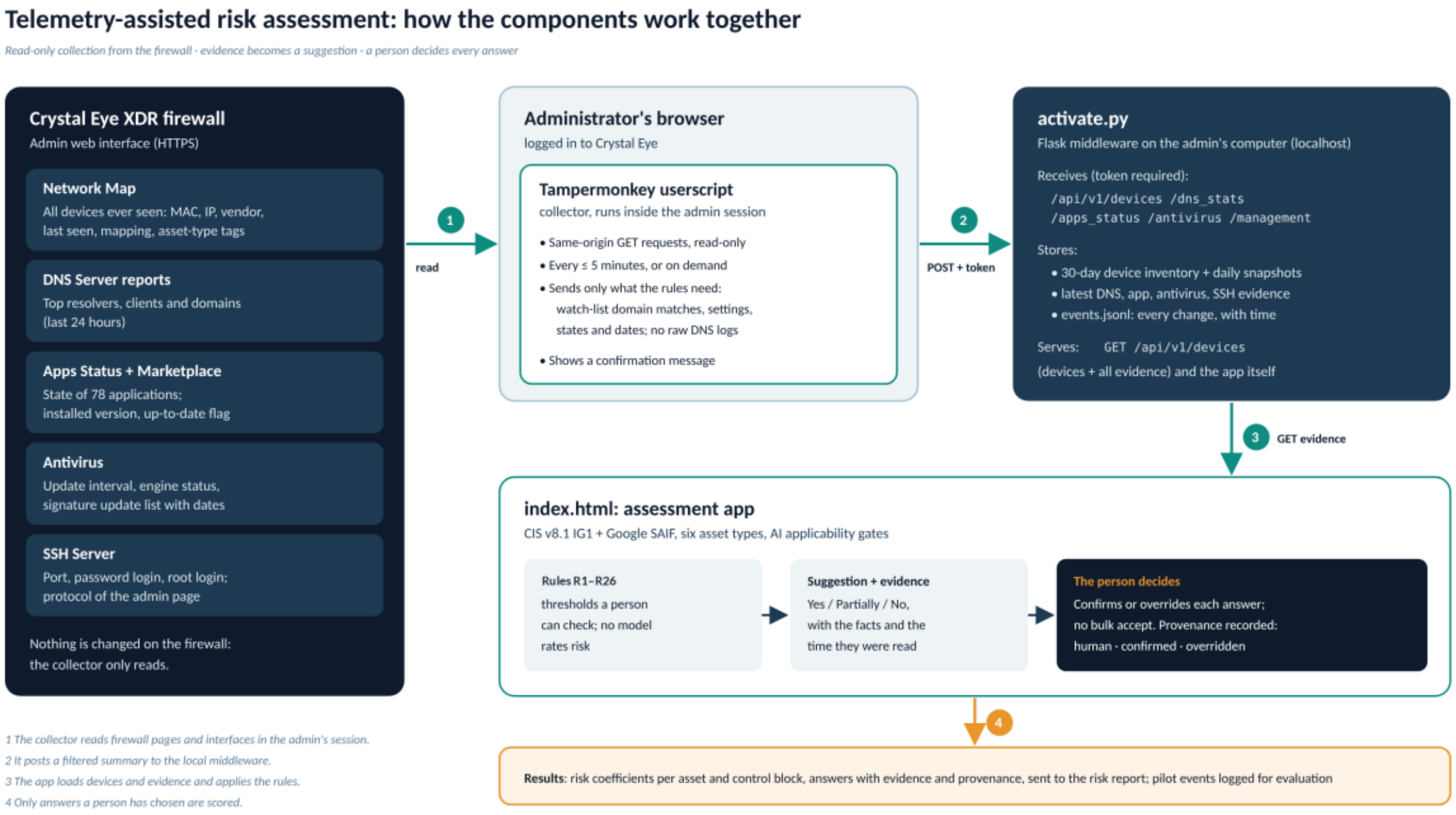

**Figure 2.** Data flow between the components of the prototype: (1) the collector reads the firewall's pages and interfaces in the administrator's session; (2) it posts a filtered summary, with a token, to the local middleware, which stores the inventory, the latest evidence and a log of every change; (3) the assessment application loads devices and evidence and applies rules R1–R26; (4) only answers chosen by a person are scored and sent to the risk report. Diagram prepared with the assistance of Claude (Anthropic) from the author's design.

## 6.1 Reading the firewall's data

The appliance exposes no documented interface for its device inventory or DNS statistics, but its administration pages load both as JSON. The requests were found by listing the requests each page makes, using the browser's developer tools (Figure 3). The device inventory comes from two requests behind the Network Map page: one returns only devices active at the moment of the request, and the other returns every device the firewall has ever recorded. Each record carries a device identifier, IP and MAC address, host and device name, vendor, device type, the firewall's device tags, mapping status, and first-seen and last-seen times (Figure 4). The DNS statistics come from the reports interface behind the DNS Server page: per-period counts by resolver, by client and by domain.

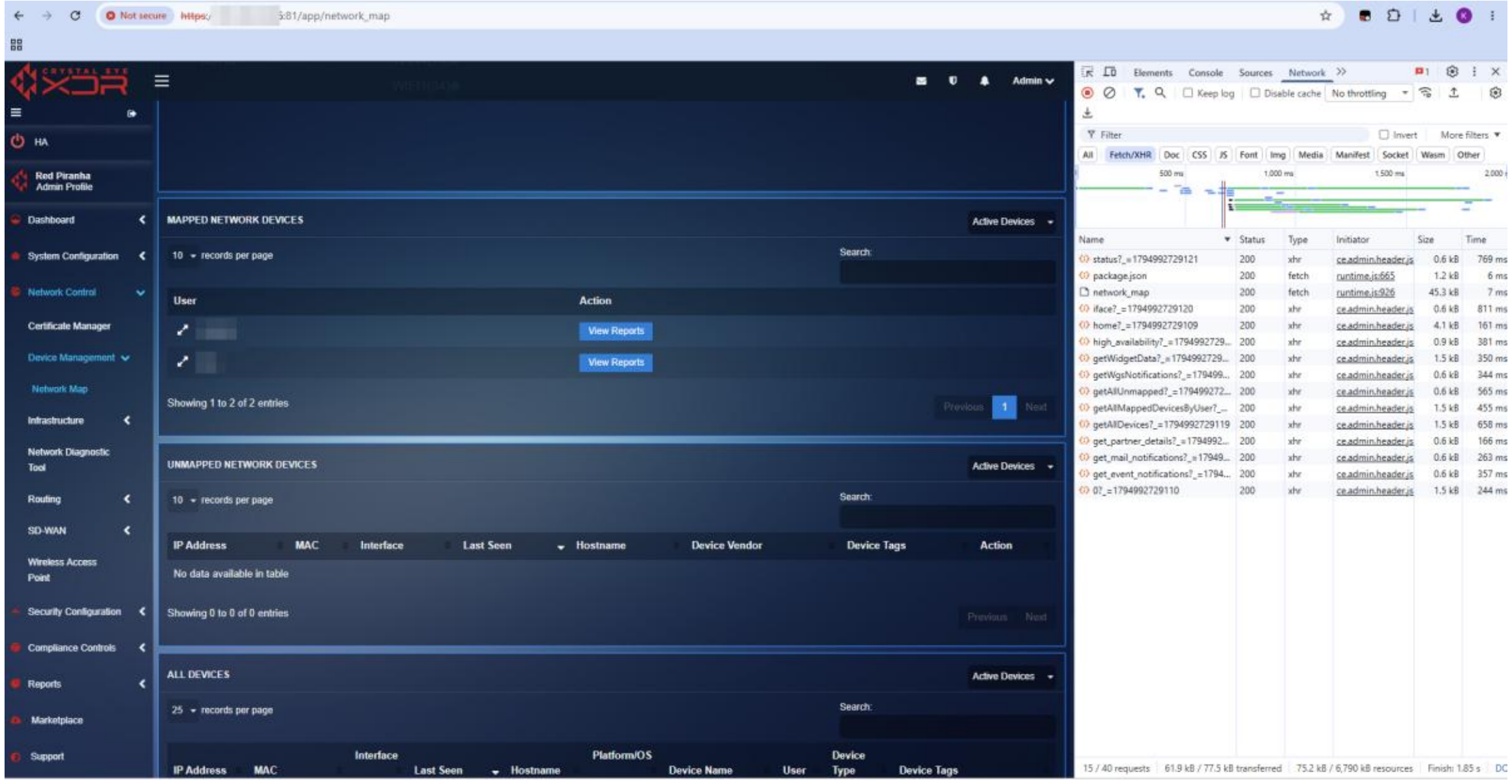

**Figure 3.** The firewall's Network Map page with the browser's network inspector listing the requests the page makes. The firewall address and usernames are pixelated.

A web page served from another address cannot read this data with the administrator's session, because the browser's same-origin policy forbids it. The collector therefore runs as a userscript inside the firewall's own pages. Its requests are same-origin, carry the administrator's existing session, and are all read-only. At most every five minutes it reads both data sources, minimises them (Section 5.5) and sends them to the middleware with a shared token.

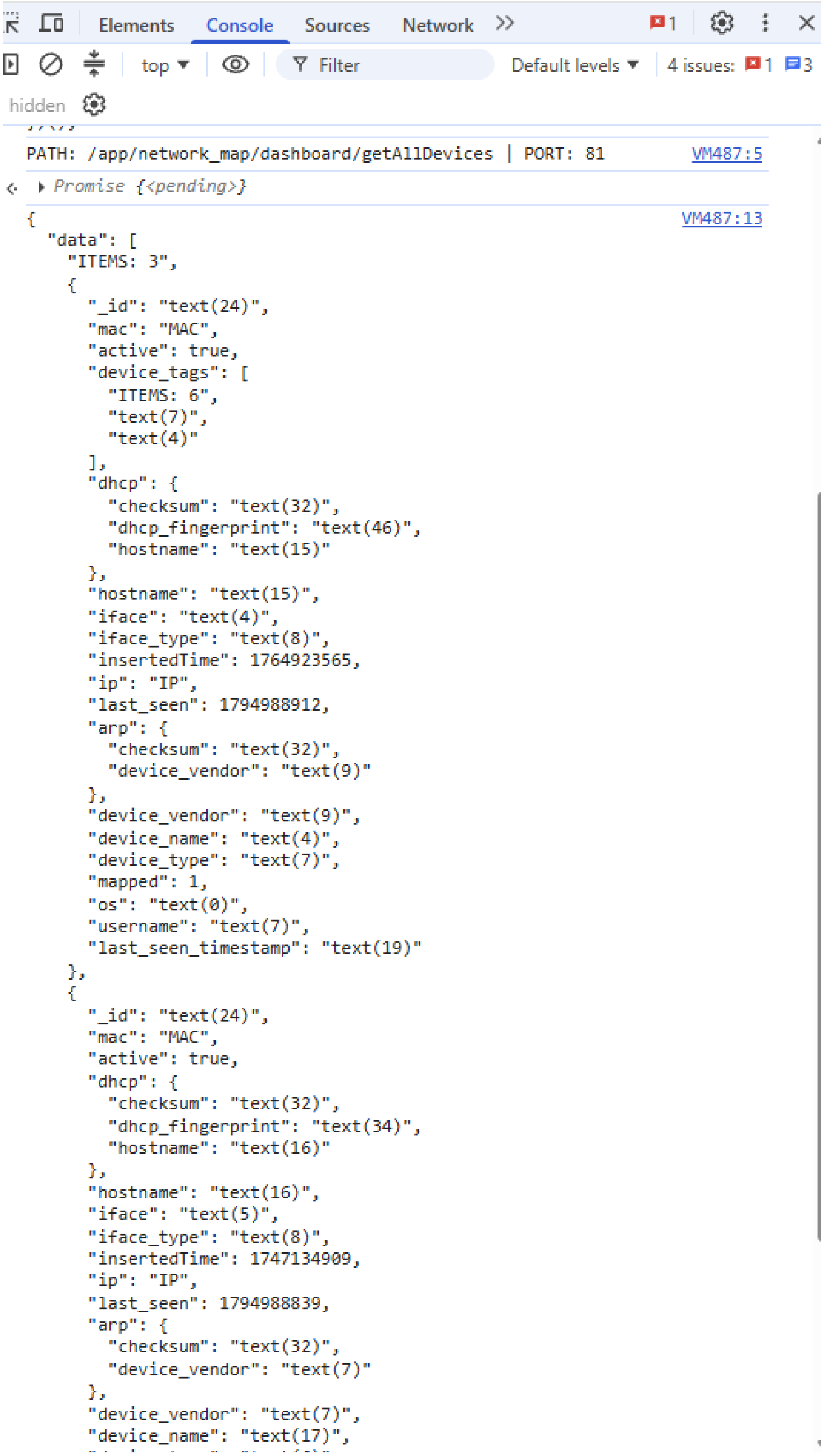

**Figure 4.** Structure of a device-list response, printed by a console script written for this study that masks every value; only field names and types are disclosed.

## 6.2 Middleware and data store

The middleware listens only on the loopback address of the administrator's workstation and never connects to the firewall itself. Table 5 lists its interface.

**Table 5.** Middleware interface.

| Request | Caller | Purpose | Protection |
| --- | --- | --- | --- |
| GET / | Browser | Serves the assessment application | Host check |
| POST /api/v1/devices | Collector | Stores the device list, updates the inventory, logs changes | Shared token |
| POST /api/v1/dns_stats | Collector | Stores minimised DNS statistics | Shared token |
| GET /api/v1/devices | Application | Returns the 30-day inventory, tags, inventory statistics and DNS evidence | Host check; no cross-origin read |
| PUT /api/v1/device_tags | Application | Sets a device's asset types | Custom request header |
| POST /api/v1/ingest_report | Application | Merges assessment results | Custom header |
| POST /api/v1/pilot_event | Application | Logs each answer with the suggestion shown | Custom header |
| GET /api/v1/pilot_stats | Researcher | Summarises the evaluation log | Host check |

The inventory keeps every device the firewall reports, with the firewall's own last-seen time. A device seen in the last 30 days belongs to the current inventory; older records count only towards the review measure of rule R1. State is kept in JSON files written atomically under a lock. An append-only event log and a daily snapshot of the device list support the evaluation. Requests to any host name other than the loopback address are refused, which blocks DNS-rebinding attacks; no cross-origin headers are sent; and changes from the application require a header that another site cannot send without a refused preflight request.

## 6.3 Assessment application

The application has four views. The home view lists the devices in the current inventory with name, MAC address, IP address, vendor, type, last-seen time, mapping status and asset types, and marks randomised MAC addresses and virtual machines (Figure 5). Asset types are read from the firewall's own device tags, so administrators tag devices where they already manage them.

The device view shows a device's facts and its assessments. The assessment does not have to start from an asset type. The risk auditor can also select an individual asset in the home view and assess it on its own; the application then opens only the questions of the asset type to which that asset belongs, and the suggestions draw on the evidence for that asset. The resulting coefficients therefore describe the controls that apply to that specific asset rather than to the asset type as a whole. The device assessments in Section 7.3 (Table 7) were made in this way.

The asset view shows the CIS blocks, then the AI part with its applicability question; each block shows its risk statement, its level and remediation instructions. The overview shows the combined view of Section 4.4.

Where a rule applies, the question shows a suggestion box with the suggested answer, the evidence sentences with its numbers, and the rule. The answer counts only when the risk auditor presses "Use suggestion" or chooses an answer; the box then states whether the suggestion was confirmed or overridden (Figure 6). A blind mode hides all suggestions and stores answers separately, so that an independent expert can assess the same network while the log still records what the system would have suggested; it is prepared for the summative evaluation and was not used in the episode reported here.

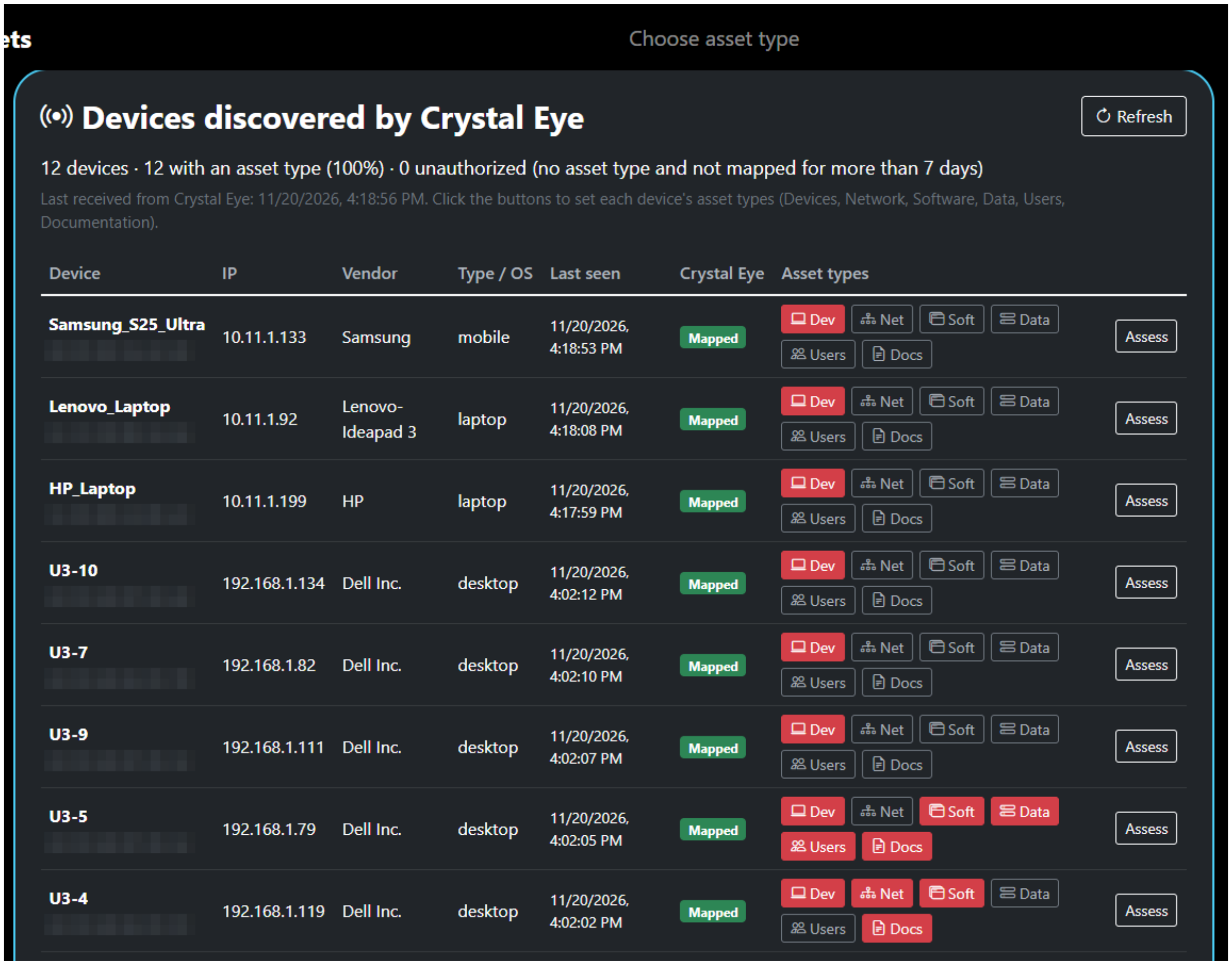

| Device | IP | Vendor | Type / OS | Last seen | Crystal Eye | Asset types | |
|---|---|---|---|---|---|---|---|
| Samsung_S25_Ultra | 10.11.1.133 | Samsung | mobile | 11/20/2026, 4:18:53 PM | Mapped | Dev Net Soft Data Users Docs | Assess |
| Lenovo_Laptop | 10.11.1.92 | Lenovo-Ideapad 3 | laptop | 11/20/2026, 4:18:08 PM | Mapped | Dev Net Soft Data Users Docs | Assess |
| HP_Laptop | 10.11.1.199 | HP | laptop | 11/20/2026, 4:17:59 PM | Mapped | Dev Net Soft Data Users Docs | Assess |
| U3-10 | 192.168.1.134 | Dell Inc. | desktop | 11/20/2026, 4:02:12 PM | Mapped | Dev Net Soft Data Users Docs | Assess |
| U3-7 | 192.168.1.82 | Dell Inc. | desktop | 11/20/2026, 4:02:10 PM | Mapped | Dev Net Soft Data Users Docs | Assess |
| U3-9 | 192.168.1.111 | Dell Inc. | desktop | 11/20/2026, 4:02:07 PM | Mapped | Dev Net Soft Data Users Docs | Assess |
| U3-5 | 192.168.1.79 | Dell Inc. | desktop | 11/20/2026, 4:02:05 PM | Mapped | Dev Net Soft Data Users Docs | Assess |
| U3-4 | 192.168.1.119 | Dell Inc. | desktop | 11/20/2026, 4:02:02 PM | Mapped | Dev Net Soft Data Users Docs | Assess |

**Figure 5.** Home view on the evaluation network: twelve devices, all with an asset type read from the firewall's device tags. MAC addresses are pixelated.

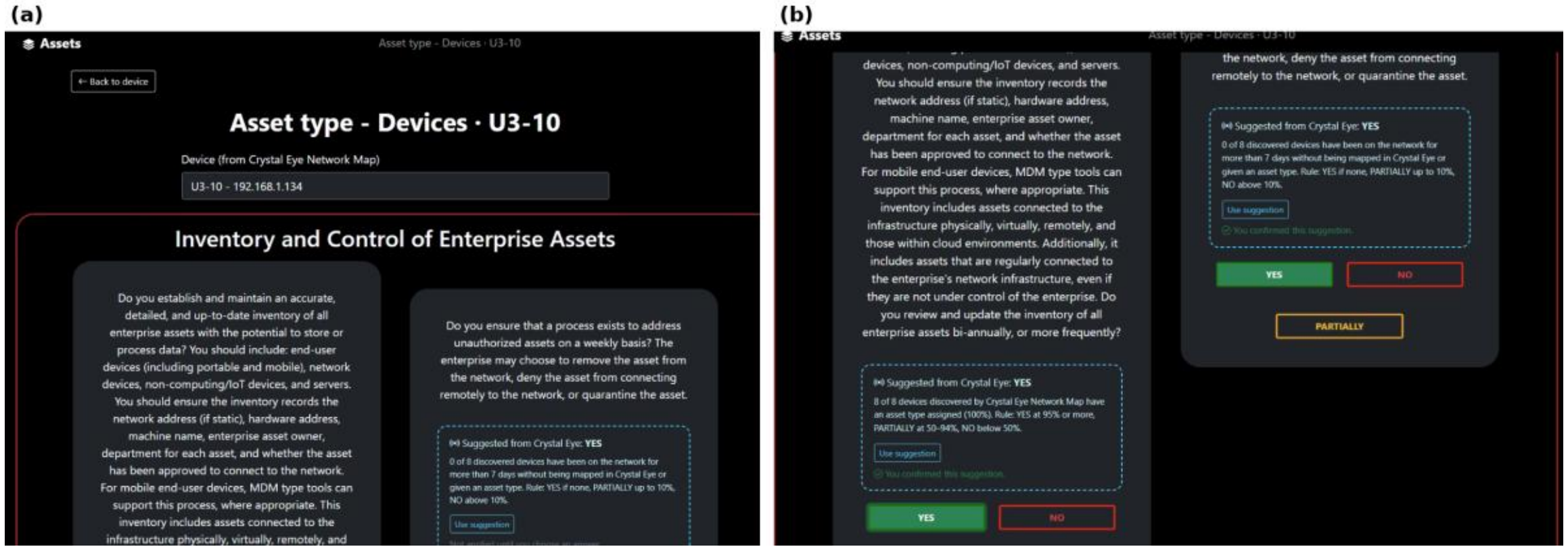

**Figure 6.** The human decision. (a) Suggestions computed from firewall data, with evidence and rule, not yet applied. (b) Both inventory suggestions confirmed by the risk auditor.

## 6.4 Deployment and integration lessons

Deployment takes about ten minutes and installs nothing on the firewall. Integrating with undocumented interfaces, however, taught five lessons that matter for any telemetry-assisted assessment:

- **The same screen can be backed by different lists.** The device request first used returned only active devices; a view selector on the page switched to a second request that returns all recorded devices. Evidence read from the first would have depended on which devices happened to be switched on.
- **Field names do not carry stable meaning.** The two device lists store the last-seen time in different fields and formats, and a field named "active" marks the record, not whether the device is online.
- **Aggregates limit evidence.** The DNS reports return the ten most frequent domains per period, and the reporting period could not be extended through the request, so infrequent services can be missed.
- **A visible module is not a collecting module.** The appliance's network threat-hunting view, which would provide per-device application and protocol data, reported no data on the evaluation network.
- **Browsers and shells interfere.** Current browsers run user scripts only after explicit permission, upgrade typed addresses to HTTPS, and copying scripts through a command shell can corrupt non-ASCII characters.

All five disappear when collection runs inside the firewall platform through a supported interface, which is the intended production design.

## 6.5 Laboratory demonstration

Before the live evaluation, the collector synchronised three devices from the appliance in a laboratory: a desktop, a smartphone and a laptop. Table 6 traces the two inventory safeguards for the desktop.

**Table 6.** Inventory safeguards in the laboratory demonstration.

| Step | Evidence shown | Suggested answer | Person's decision |
| --- | --- | --- | --- |
| Before tagging, 1.1 | 0 of 3 discovered devices have an asset type (0%) | No | – |
| After tagging all three, 1.1 | 3 of 3 devices have an asset type (100%) | Yes | Confirmed |
| After tagging, 1.2 | 0 of 3 devices unmapped and untagged for more than 7 days | Yes | Confirmed |

Confirming both suggestions yields a coefficient of 0 (Insignificant) for CIS control 1 on that device, and the result reaches the dashboard labelled as firewall evidence confirmed by a person. A functional test with synthetic data covered the other branches, including an override, and security checks confirmed that the middleware rejected data without the token, changes without the page's header, requests to a foreign host name, and cross-site submissions.

## 7 Evaluation on a live laboratory network

The evaluation asks whether the method holds up in its intended use (Hevner et al., 2004): whether the firewall's evidence is complete and stable, whether the suggestions it produces are informative, whether people still decide, whether the AI part reveals risk that the CIS part misses, and how much of the assessment the evidence rules automate.

### 7.1 Setting

The evaluation network is a laboratory network, with nine wired desktop computers on one firewall interface and three wireless devices (a smartphone and two laptops) on another. The firewall runs its standard configuration, unchanged for the study except where the administrator acted on a finding, which is reported as such. At the start, the real device list was recorded from the firewall console and serves as ground truth. Users were informed, and usernames are not collected.

### 7.2 Procedure and measures

The administrator tags devices with asset types in the firewall and assesses the organisation and selected devices with suggestions shown. The measures are: discovery coverage against ground truth; the evidence and suggestion of each rule, with the time it was read; the risk auditor's decision on each suggestion; per device, the worst CIS coefficient against the worst AI coefficient; the share of assessment items for which a rule suggests an answer; and observations, each recorded with its consequence and, where one was made, the design response. Agreement with independent experts is left to the summative, multi-site episode (Section 10); this episode asks whether the design holds on a real laboratory network and what it must change to do so.

### 7.3 AI inside ordinary assets

The firewall listed all twelve real devices once they were switched on, and all twelve carried an asset type. In two device assessments, a desktop and the smartphone, the inventory rules produced four suggestions, which the administrator confirmed; on a fully tagged network with no unauthorised devices these confirmations say little about accuracy, and the rules are examined individually in Sections 7.4 and 7.5.

The device assessments showed the central claim of the method (Table 7). For both devices the AI applicability question was answered Yes: the smartphone runs vendor-supplied on-device AI, and for the desktop the administrator, who knows the software installed on it, reported other AI software in use. No rule could have suggested this answer: AI on a desktop is not visible in the firewall's data (O21). On both, the worst CIS coefficient was Medium or lower while the worst AI coefficient was 10, Very High (Figures 7 and 8). An assessment limited to IG1 would have reported both as low-to-medium risk.

**Table 7.** Block coefficients (0–10) and levels, Devices asset type. The smartphone's CIS 4 value includes a question that does not apply to end-user devices (observation O10).

| Block | Smartphone | Desktop |
| --- | --- | --- |
| CIS 1 Inventory of enterprise assets | 0.00 Insignificant | 0.00 Insignificant |
| CIS 4 Secure configuration | 6.25 Medium | 2.50 Low |
| CIS 9 Email and web browser protections | Not assessed | 5.00 Medium |
| CIS 10 Malware defences | Not assessed | 3.33 Low |
| SAIF Model Exfiltration | 10.00 Very High | 10.00 Very High |
| SAIF Model Deployment Tampering | 5.00 Medium | 7.50 High |
| **Worst CIS / worst AI** | **6.25 / 10.00** | **5.00 / 10.00** |

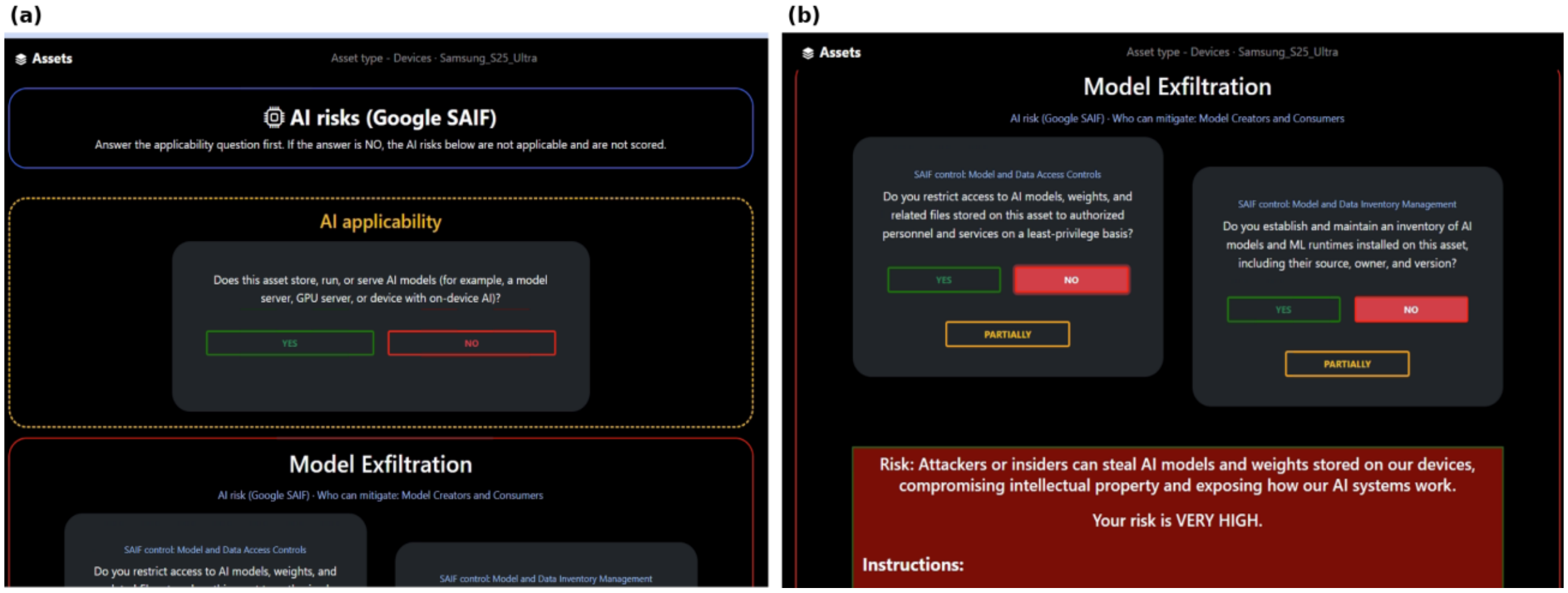

**Figure 7.** AI inside an ordinary asset. (a) The AI applicability question that opens the AI part of the smartphone's Devices assessment. (b) With the gate answered Yes, Model Exfiltration is assessed: neither control is in place, so the coefficient is 10 (Very High).

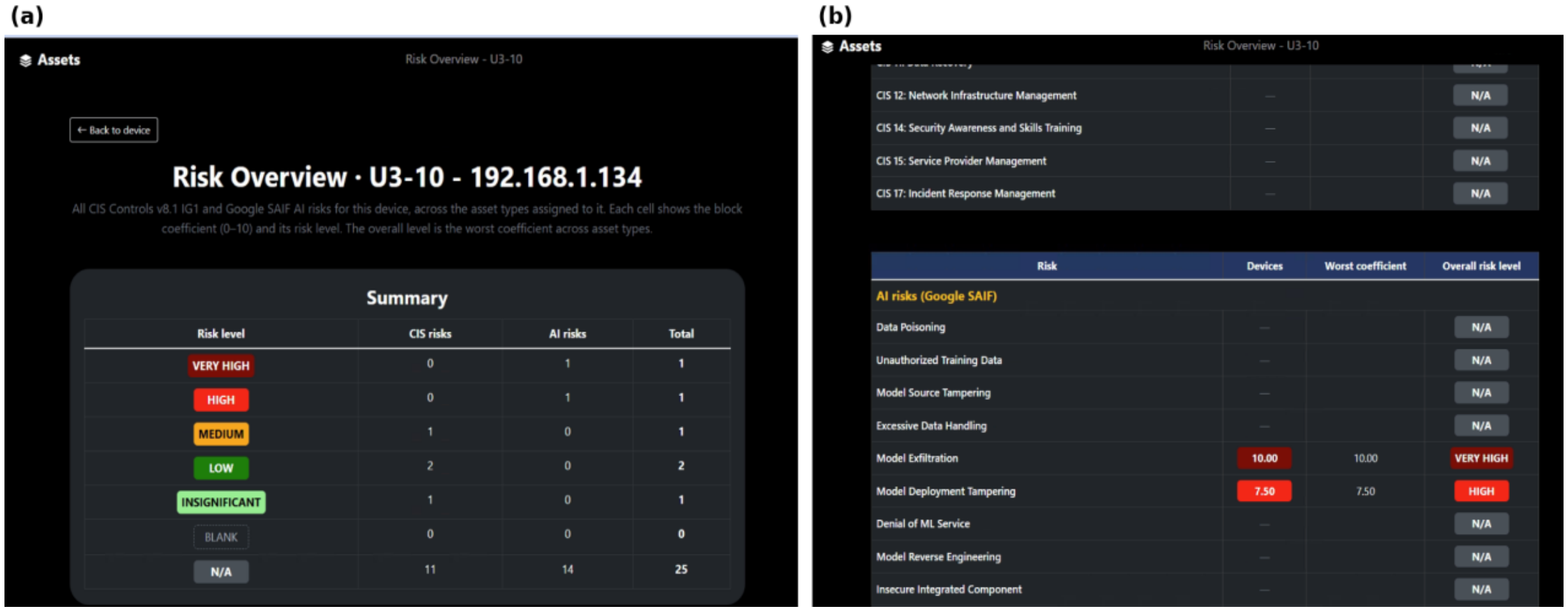

**Figure 8.** Risk overview for the desktop. (a) The four CIS risks assessed range from Insignificant to Medium, the two AI risks are Very High and High. (b) The AI rows with the worst coefficient per risk. In the version shown, N/A also marks risks outside the device's asset types; a later version labels these Not assessed.

## 7.4 Rules for what the firewall observes on the network

Rules R1 to R9 answer from what the firewall observes on the network: its device records and its DNS statistics. They were developed iteratively during the evaluation as the firewall's data was explored; where the evaluation changed a rule, the change is reported with the rule. Table 8 and Figure 9 give the evidence and suggestions of these rules for the organisation-wide assessment.

**Table 8.** Evidence and suggestions of rules R1–R9 (organisation level).

| Rule | Evidence | Suggested |
| --- | --- | --- |
| R1 Inventory | 14 of 14 devices seen in the last 30 days have an asset type (100%); 55 of 78 devices the firewall remembers were not seen for more than 180 days (71%), the oldest since May 2024. Shown, not scored: 2 of 14 recent devices (23 of 78) use randomised MAC addresses; 1 virtual machine | No |
| R2 Unauthorised assets | 0 of 14 recent devices untagged and unmapped for more than 7 days | Yes |
| R3 DNS filtering | 15,102 of 15,119 DNS queries in 24 hours answered by the firewall; 17 sent directly to three public resolvers | Partially |
| R4 Unauthorised software | 280 lookups in 24 hours of a domain used by software commonly classed as potentially unwanted | No |

| Rule | Evidence | Suggested |
| --- | --- | --- |
| R5 AI applicability, Devices | Smartphone matched a model with on-device AI | Yes (smartphone) |
| R6–R9 AI applicability | No AI service domain among the ten most frequent domains | No suggestion |

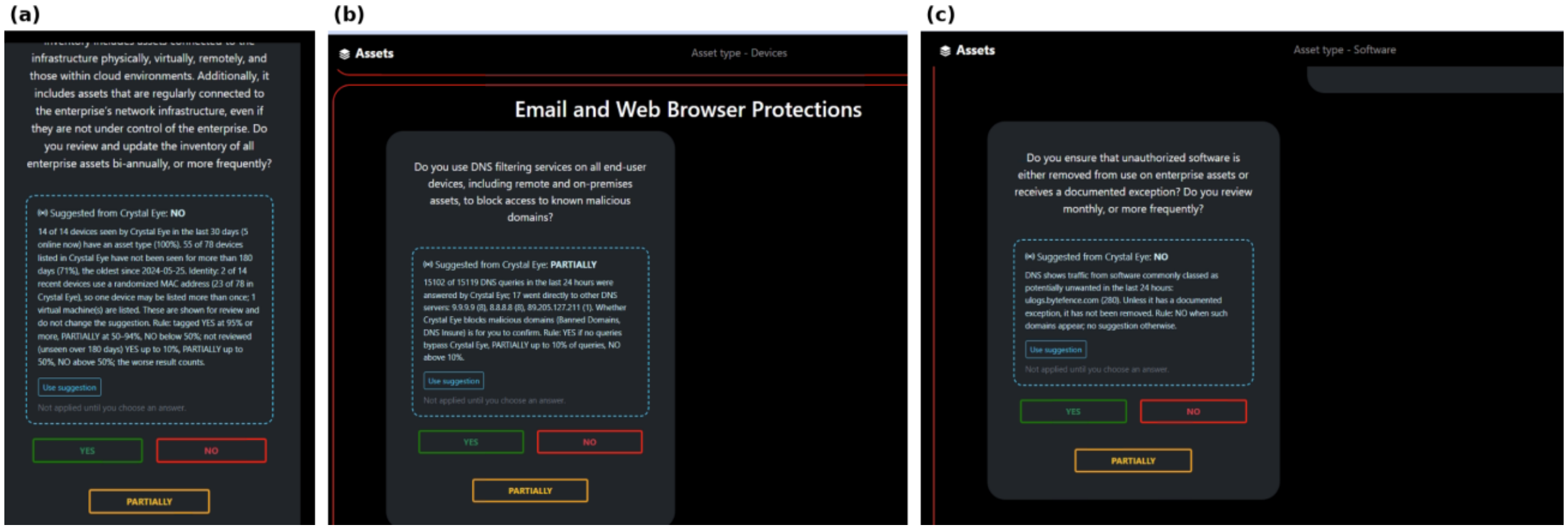

**Figure 9.** Suggestions of rules R1, R3 and R4, from firewall evidence and awaiting the risk auditor's decision: (a) asset inventory, (b) DNS filtering, (c) unauthorised software.

### 7.4.1 R1: Asset inventory (CIS 1.1)

Rule R1 answers CIS 1.1, which asks for a detailed inventory of enterprise assets that is reviewed at least every six months. It measures two things from the firewall's device records: the share of devices seen in the last 30 days that carry an asset type, and the share of all recorded devices that have not been seen for more than six months. On the evaluation network every recent device was tagged, but 55 of the 78 recorded devices (71%) had not been seen for more than six months, so R1 suggested No (Table 8, Figure 9a; O3). Without the rule, the risk auditor would have to export the device list and compare last-seen dates by hand; with it, the answer reflects the review requirement that a questionnaire answer easily overlooks. The evaluation also changed the rule: the firewall's list of active devices rose and fell with the working day, so the inventory is built from the list of all recorded devices with a 30-day window based on the firewall's own last-seen times (O1). Randomised MAC addresses and virtual machines are shown with the evidence but do not change the suggestion (O5).

### 7.4.2 R2: Unauthorised assets (CIS 1.2)

Rule R2 answers CIS 1.2, which asks that unauthorised assets be addressed. It lists the devices seen in the last 30 days and known for more than seven days that have neither an asset type nor a mapping. On the evaluation network there were none, and R2 suggested Yes (Table 8). The rule saves the risk auditor from searching the network map for unknown devices, but its answer is only as good as the tags it relies on: tags set on historic records, or set by the product by default, can hide a device that no person has reviewed (O4, O22).

### 7.4.3 R3: DNS filtering (CIS 9.2)

Rule R3 answers CIS 9.2, DNS filtering on all end-user devices, from two kinds of evidence. The DNS statistics show which share of queries the firewall's filtering resolver answers and which go directly to public resolvers: 15,102 of 15,119 queries were answered by the firewall and 17 bypassed it, so on coverage alone R3 suggested Partially (Table 8, Figure 9b; O6). The rule was then extended to read the update history of the filtering block list, so that the answer also reflects the currency of what is blocked; with the block list older than 30 days, R3 suggests No (Figure 17a). Without the rule, the risk auditor would need the DNS statistics and the block list's update history from two separate pages of the DNS server, the second of which is easily omitted.

### 7.4.4 R4: Unauthorised software (CIS 2.3)

Rule R4 answers CIS 2.3, which asks that unauthorised software be removed or documented as an exception. It compares the domains looked up on the network with a watch list of domains used by software commonly classed as potentially unwanted. One such domain was looked up 280 times in 24 hours, and R4 suggested No (Table 8, Figure 9c; O7). R4 makes only negative suggestions, because the absence of a lookup does not show that no unauthorised software is installed. Its benefit is that the risk auditor learns of active unwanted software without an inventory of every endpoint.

### 7.4.5 R5: AI applicability of devices

Rule R5 suggests the answer to the AI applicability question of the Devices asset type, per device. It compares the device's vendor and model with a list of models known to ship on-device AI, and device names with patterns that indicate an AI or GPU server. The smartphone matched a model with on-device AI, and R5 suggested Yes (Table 8), which opens the AI part of the device's assessment, where SAIF risks such as Model Exfiltration are assessed (Section 7.3, Figure 7). Where no model is recognised, R5 makes no suggestion, because a desktop can run AI software that the firewall cannot see (O21).

### 7.4.6 R6–R9: AI applicability of the Network, Software, Users and Documentation asset types

Rules R6 to R9 suggest the answer to the AI applicability question for the Network, Software, Users and Documentation asset types at organisation level. They compare the domains looked up on the network with a watch list of AI service domains; a lookup shows that AI services are in use and suggests Yes. On the evaluation network no AI service domain appeared among the ten most frequent domains, so the rules made no suggestion rather than a No (Table 8). The benefit is that AI use becomes visible without asking every user, while the absence of evidence is never turned into a negative answer. Only lookups of watch-list domains leave the firewall (Section 5.5).

## 7.5 Rules for the firewall's own controls

Rules R1 to R9 use what the firewall observes on the network. Many IG1 safeguards, however, concern controls that the firewall itself implements: software updates (12.1), anti-malware (10.1, 10.2), audit logs (8.2, 8.3), backups and recovery data (11.2–11.4), secure management (4.6, 4.7), multifactor authentication (6.4, 6.5), accounts (5.1, 5.3), vulnerability management (7.1) and incident handling (17.1). Without telemetry, a risk auditor answers each of these by opening the relevant console pages, reading settings and logs and judging them against the safeguard; this is where most of the time of an assessment goes, and where answers from memory are least reliable. Rules R10 to R26, described below, do this reading automatically and present each suggestion with the evidence behind it. Their first source is the firewall's Apps Status report, which lists the 78 installed applications and their state (Figure 10); the report has no data interface and is parsed from its HTML, and a second, undocumented interface of the appliance's application store reports whether each application is up to date. Further pages and interfaces were added rule by rule, and every change of a state is recorded as an event, so that a suggestion can always be traced to the state of the firewall when it was made.

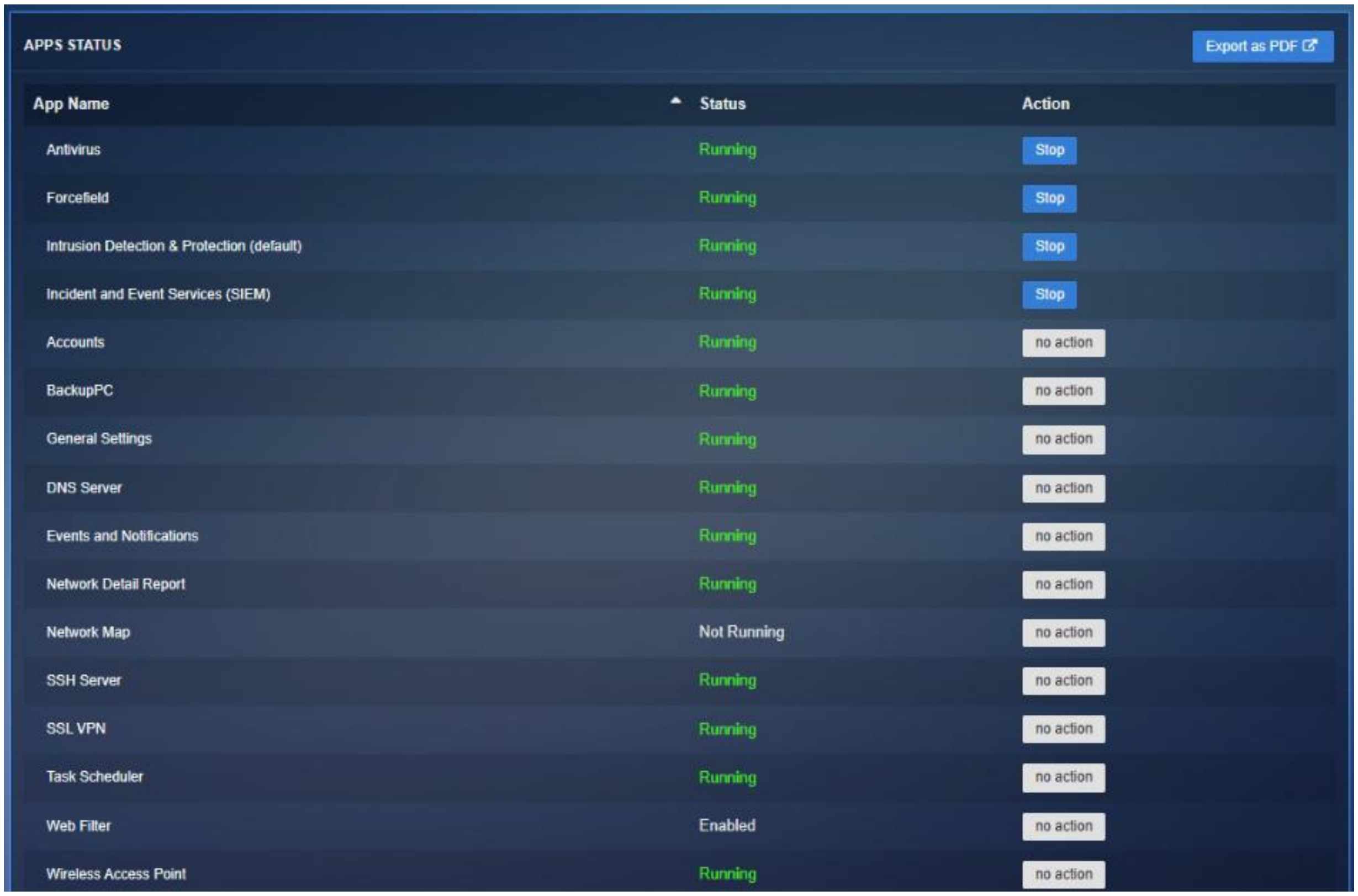

APPS STATUS

Export as PDF

| App Name | Status | Action |
| --- | --- | --- |
| Antivirus | Running | Stop |
| Forcefield | Running | Stop |
| Intrusion Detection & Protection (default) | Running | Stop |
| Incident and Event Services (SIEM) | Running | Stop |
| Accounts | Running | no action |
| BackupPC | Running | no action |
| General Settings | Running | no action |
| DNS Server | Running | no action |
| Events and Notifications | Running | no action |
| Network Detail Report | Running | no action |
| Network Map | Not Running | no action |
| SSH Server | Running | no action |
| SSL VPN | Running | no action |
| Task Scheduler | Running | no action |
| Web Filter | Enabled | no action |
| Wireless Access Point | Running | no action |

**Figure 10.** Part of the firewall's Apps Status report, as read by the collector. The security services run, while the device-mapping module (Network Map) is not running.

### 7.5.1 R10: Network infrastructure up to date (CIS 12.1)

Rule R10 answers CIS 12.1, which asks that network infrastructure be kept up to date. For the 18 firewall applications found in the appliance's application store it reads a flag that states whether the installed version is current. With all flags current, R10 suggested Yes (Figure 11a), with the reservation that the risk auditor confirms that the update check ran, and that switches and access points are outside the firewall's view. R18 completes the evidence for the same safeguard (Section 7.5.9).

### 7.5.2 R11: Anti-malware deployed (CIS 10.1)

Rule R11 answers CIS 10.1, deployment of anti-malware software, from the state of the gateway antivirus in the Apps Status report. With the antivirus running it suggested Partially (Figure 11b): a gateway antivirus scans files that cross the firewall but shows nothing about anti-malware on the endpoints, which the risk auditor confirms (O12). The rule replaces a manual check of the service with a reading repeated at every collection.

### 7.5.3 R12: Collection of audit logs (CIS 8.2)

Rule R12 answers CIS 8.2, collection of audit logs, from the state of the SIEM, intrusion detection, event and forensic logging services, and from the log sources selected for forensic archiving. With the SIEM running it suggested Partially (Figure 11c), since a SIEM on the firewall collects network events but not operating system or application logs. The log sources make the evidence specific: two of four sources were selected for archiving, and after the administrator selected the missing two the next read reported four of four (Section 7.5.10).

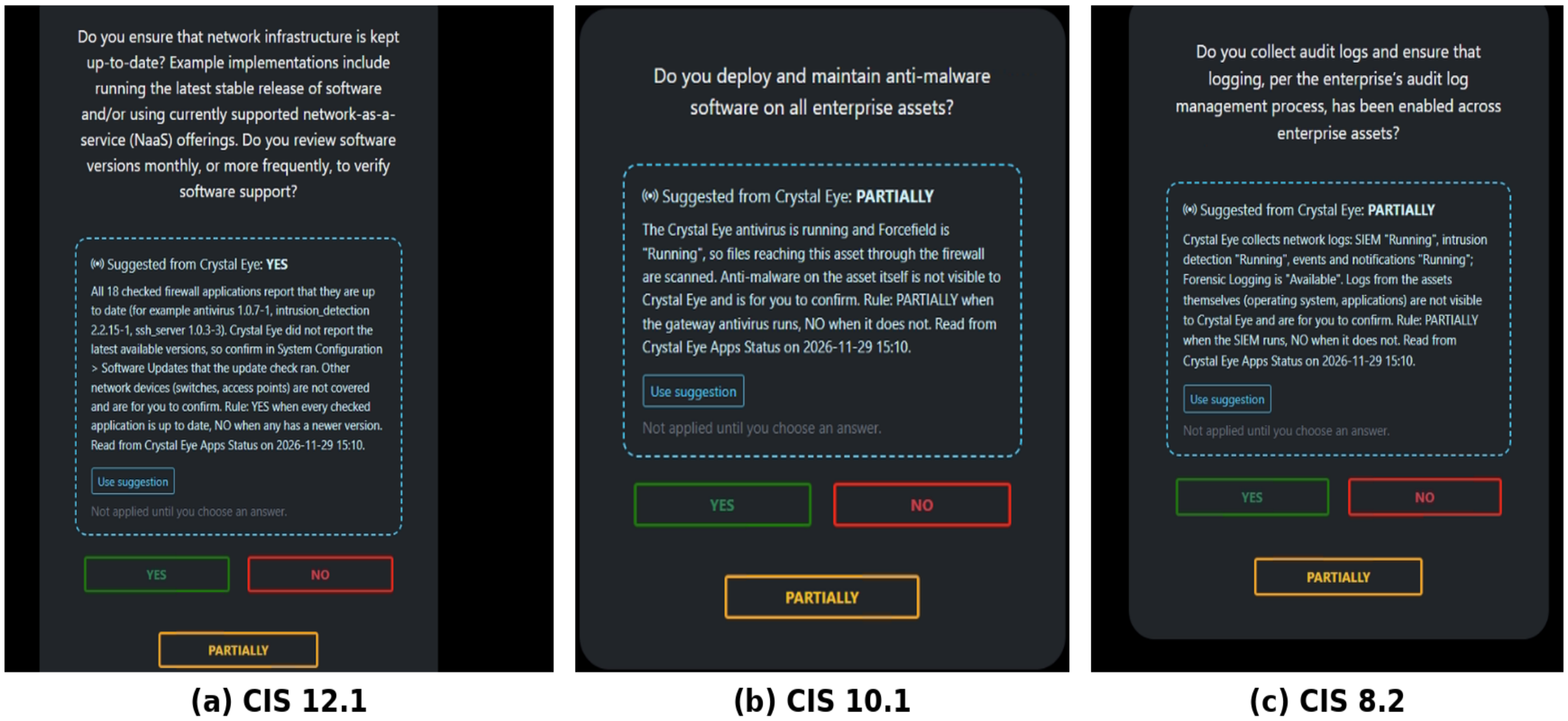

**Figure 11.** Suggestions from application status, awaiting the risk auditor's decision: (a) CIS 12.1 network infrastructure up to date, (b) CIS 10.1 anti-malware, (c) CIS 8.2 audit logs.

### 7.5.4 R13: Automated backups, service state (CIS 11.2)

Rule R13 answers CIS 11.2, automated backups, from the state of the network backup service. It suggests only No, when the service is not running, because a running service alone does not show that backups are made. On the evaluation network the service was running and R13 made no suggestion; R17 answers the question from the backups themselves (Section 7.5.8).

### 7.5.5 R14: Anti-malware signature updates (CIS 10.2)

Rule R14 automates safeguard 10.2, automatic updating of anti-malware signatures. It reads the configured update interval, the state of the scanning engine and the dates of the signature updates, three facts that a risk auditor would otherwise collect from three different pages, and suggests Yes only when an interval is set, the engine runs and the newest update is at most seven days old. On the evaluation network the newest update was older than that, so R14 suggested No, with the dates as evidence (Figure 12). Because every change in the date of the newest update is recorded, a later successful update turns the suggestion to Yes at the next read without a new assessment.

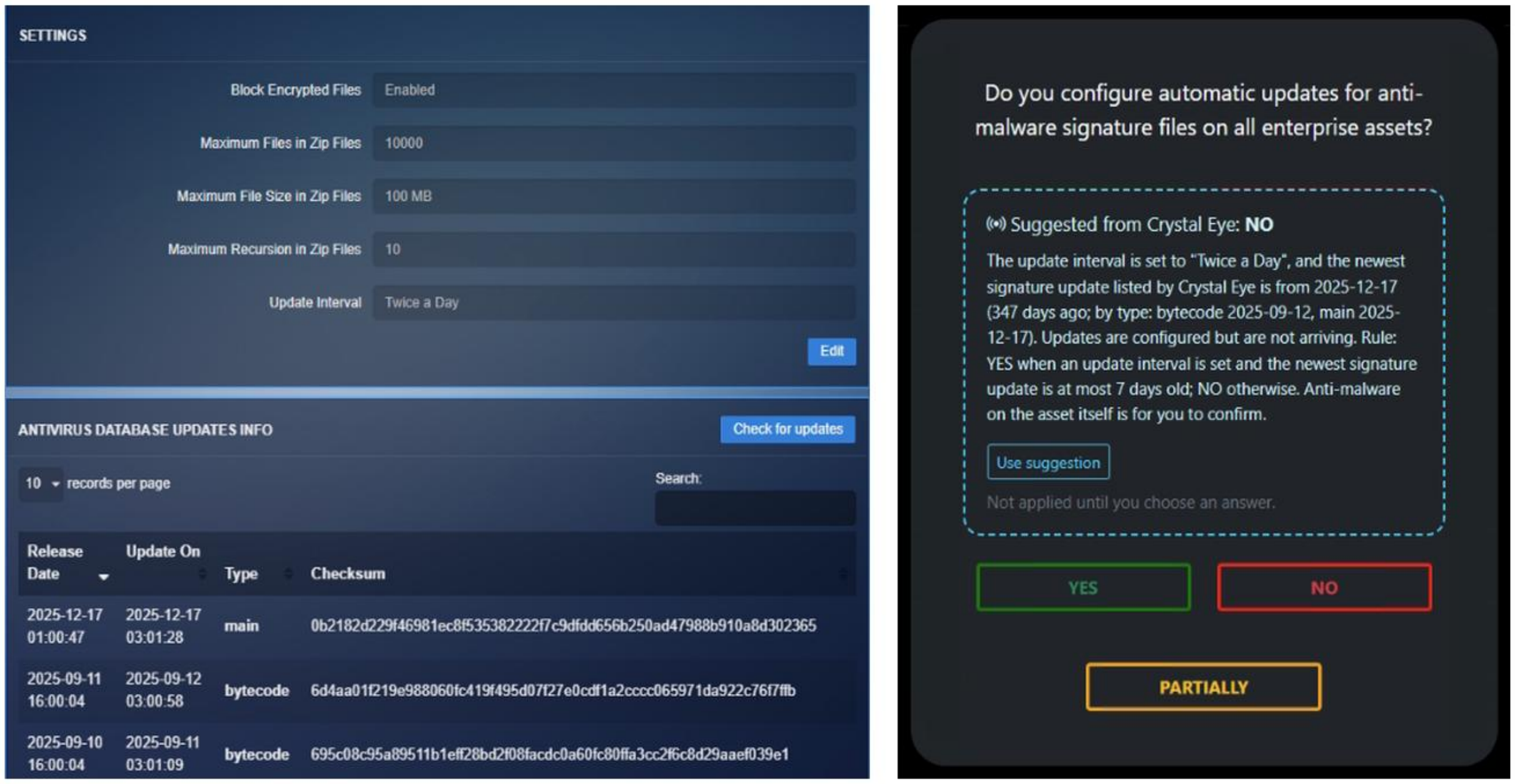

**(a) Antivirus settings and update list**

**(b) Suggestion for CIS 10.2**

**Figure 12.** Evidence for automatic signature updates: (a) the update interval and the dates of signature updates read by rule R14; (b) the resulting suggestion for CIS 10.2, with the evidence.

### 7.5.6 R15: Default accounts (CIS 4.7)

Rule R15 answers CIS 4.7, management of default accounts. Instead of asking the administrator how the firewall is managed, it reads the firewall's SSH server settings: with direct login as root allowed, R15 suggested No (Figure 13b). When root cannot log in, the rule suggests Partially, since default accounts on other assets are not visible to the firewall.

### 7.5.7 R16: Secure management of assets (CIS 4.6)

Rule R16 answers CIS 4.6, secure management of enterprise assets and software, from the protocol of the firewall's administration page and its SSH settings. Administration used encrypted protocols, HTTPS and SSH, so R16 suggested Partially and listed the remaining weaknesses, the default port, password authentication and root login, as evidence (Figure 13c). The management of other assets is left to the risk auditor.

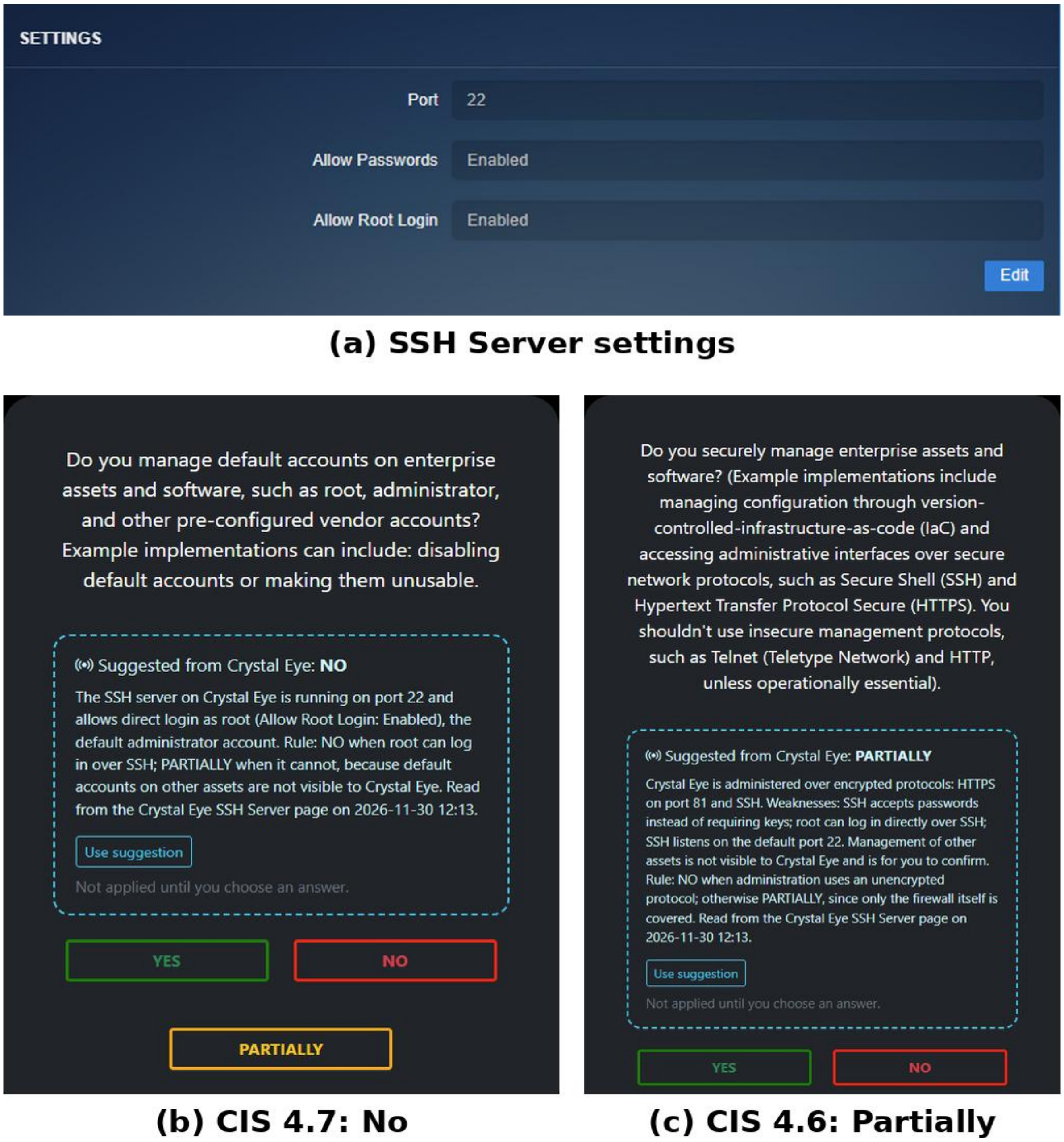

**Figure 13.** Management access: (a) the firewall's SSH server settings; (b) the suggestion for CIS 4.7 is No, because root can log in over SSH; (c) the suggestion for CIS 4.6 is Partially, with the weaknesses listed.

### 7.5.8 R17: Automated backups, backup content (CIS 11.2)

Rule R17 completes the answer to 11.2 from the backup page itself: the storage warning, the hosts configured for backup with their schedule and method, and the size of the backup pool reported in the nightly log. The risk auditor thus receives in one suggestion what would otherwise require reading the backup configuration and its logs. On the evaluation network the external storage was not available and the pool held no files, so R17 suggested No (Figure 14). Only counts and the warning leave the firewall, while host addresses and user names do not.

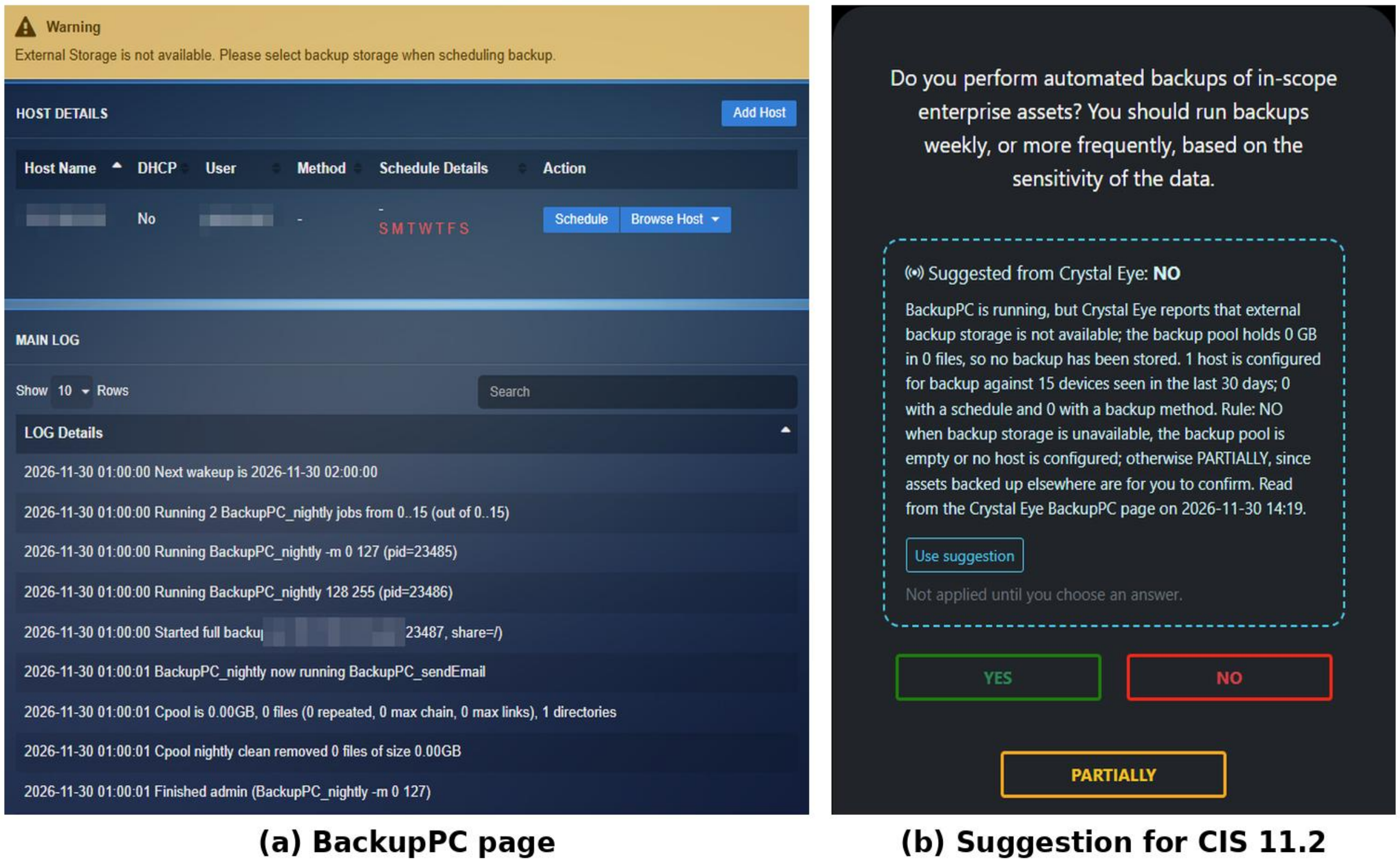

**Figure 14.** Backups: (a) the BackupPC page warns that external storage is not available, and its log reports a backup pool of 0 files; host address and user name are pixelated; (b) the resulting suggestion for CIS 11.2 is No.

### 7.5.9 R18: Releases and system updates (CIS 12.1)

Rule R18 completes the answer to 12.1. It reads the releases offered to the appliance with the one that is running, and the history of system package updates with their dates. The appliance ran the newest release it was offered and had received package updates in the last 31 days, so, together with R10, R18 suggested Yes (Figure 15). The evidence still states that network devices other than the firewall are for the risk auditor to confirm. The rules thus confirm a control that works with the same kind of evidence with which they report one that does not (O16).

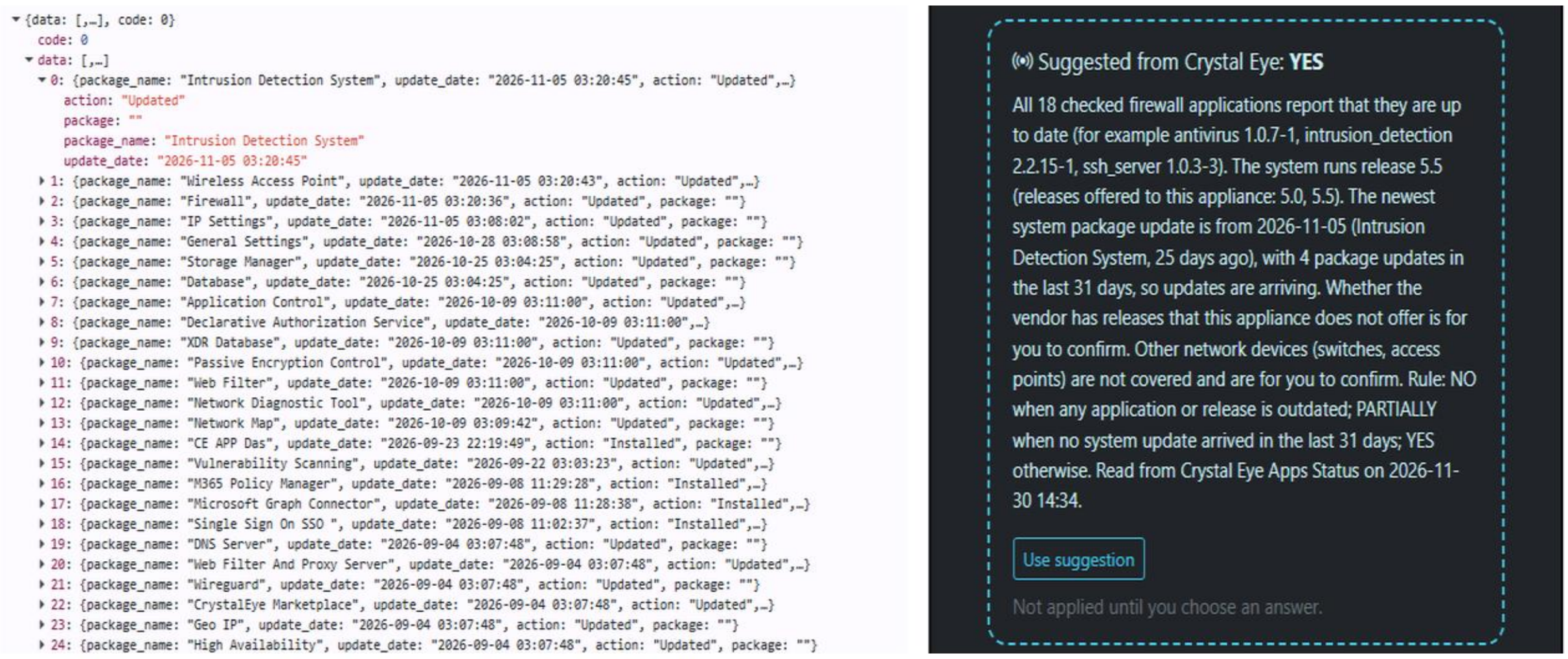

**(a) System update history**

**(b) Suggestion for CIS 12.1**

**Figure 15.** System updates: (a) the update history returned by the firewall's software update interface, newest first; (b) the resulting suggestion for CIS 12.1 is Yes, with release, last update and remaining reservations stated.

### 7.5.10 R19: Audit log storage (CIS 8.3)

Rule R19 answers 8.3 from the list of forensic log archives, with their dates and storage locations, and from the scheduled archive jobs; the log sources selected for archiving extend R12 for 8.2. At the first read no archive was newer than 45 days and two of four log sources were selected, so R19 suggested No for 8.3 and R12 reported two of four for 8.2. The administrator then selected the missing sources and created an archive with a monthly job. The next reads reported four of four for 8.2 and Partially for 8.3, the remaining gap being that the archives are kept only on the firewall (Figure 16). The cycle shows a further benefit of reading telemetry repeatedly: the evidence confirms a correction as soon as it is made, and the event log records when it was made (O18).

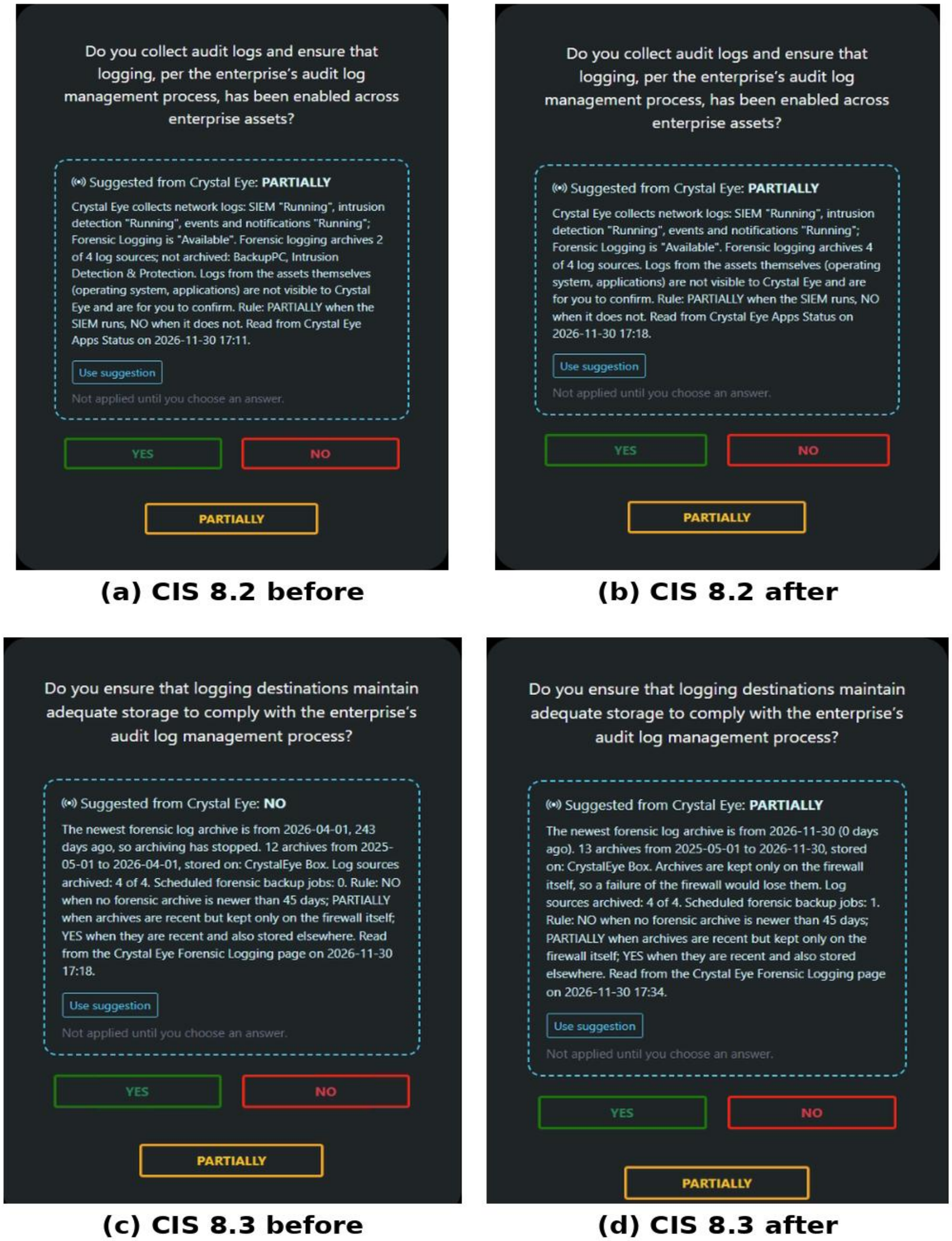

**Figure 16.** Forensic logging: (a) for CIS 8.2, two of four log sources are archived, without intrusion detection; (b) after the administrator selected the missing sources, the next read reports four of four; (c) for CIS 8.3 the suggestion is No, because the newest archive is from 1 April 2026; (d) after a manual archive and a new monthly job, the next read suggests Partially, because the archives are kept only on the firewall.

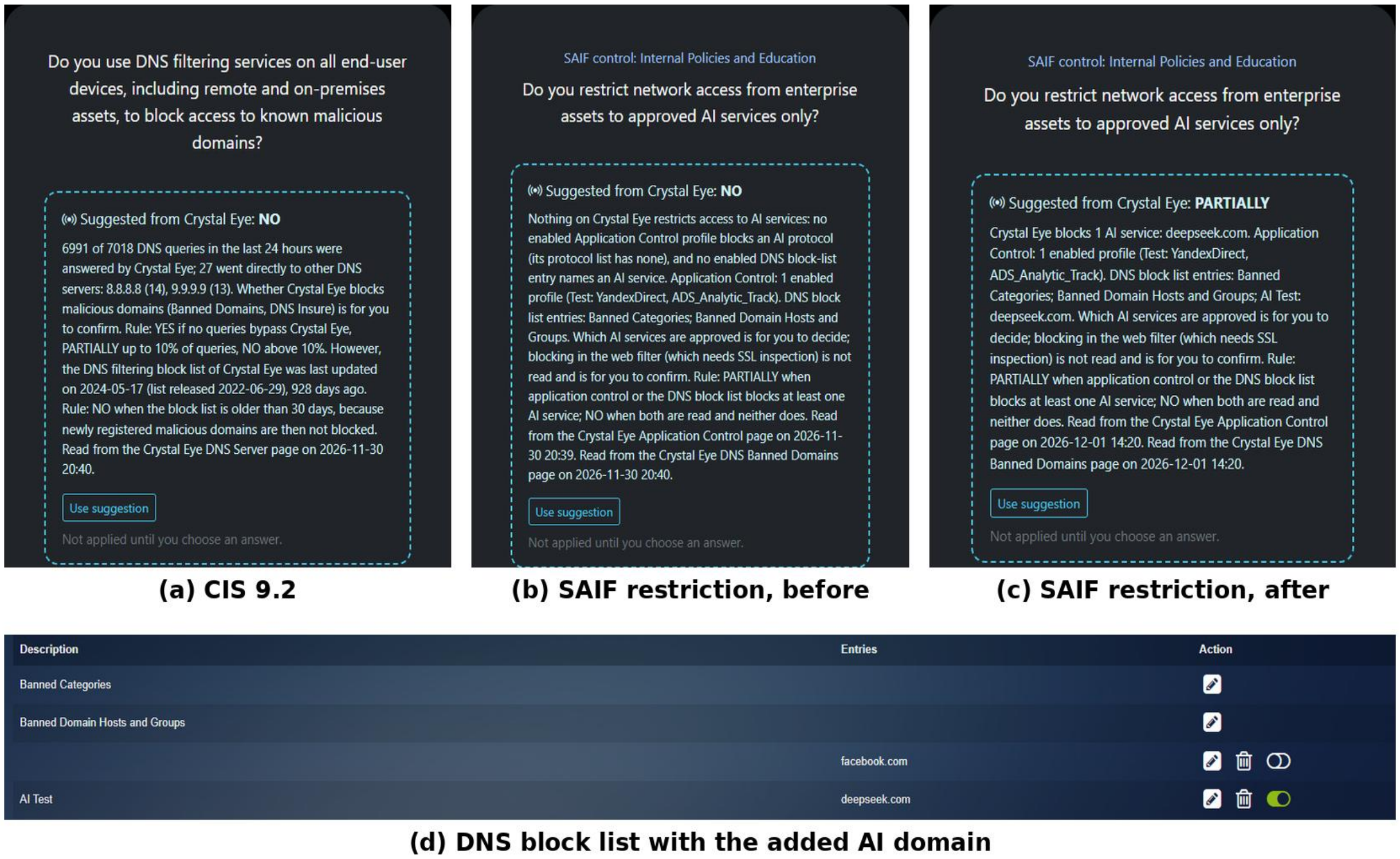

| Description | Entries | Action |
| --- | --- | --- |
| Banned Categories | | |
| Banned Domain Hosts and Groups | | |
| | facebook.com | |
| AI Test | deepseek.com | |

**(d) DNS block list with the added AI domain**

**Figure 17.** DNS evidence: (a) for CIS 9.2 the suggestion is No, because the filtering block list is older than 30 days; (b) for the SAIF control restricting access to approved AI services, the suggestion is No, because nothing on the firewall blocks an AI service; (c) after the administrator added an AI domain to the DNS block list, the next read suggests Partially; (d) the DNS block list with the added entry.

### 7.5.11 R20: Restricting access to approved AI services (SAIF)

Rule R20 is the first rule for a SAIF control rather than for AI presence. The SAIF control restricts access from enterprise assets to approved AI services; the rule reads the two places where the firewall can block a service: the protocols blocked by enabled application control profiles, and the domains in enabled DNS block-list entries. The application control profile blocked two advertising protocols, and its protocol list contains no AI service at all (O19); the DNS block list held one disabled entry. R20 therefore suggested No, independent of whether AI services were seen in use, because the question concerns the control, not the usage (Figure 17b). The administrator then added one AI domain to the DNS block list, and the next read suggested Partially, naming the blocked service (Figure 17c, d). Partially, not Yes, because only the administrator knows which AI services are approved; the rule shows what is blocked and leaves the judgement of completeness to the person.

### 7.5.12 R21: Logging and monitoring traffic to AI services (SAIF)

Rule R21 covers the other control of the same SAIF risk, logging and monitoring traffic to external AI services. It needs no new collection: the SIEM state comes from the application status, and the DNS statistics show what share of lookups the firewall answers and logs. With the SIEM running and 0.4% of queries bypassing the firewall, R21 suggested Partially: the firewall records which AI services are reached, but not what is sent to them, and it cannot see traffic between AI agents and their tools (Figure 18). With R20 and R21 both controls of this SAIF risk now carry evidence.

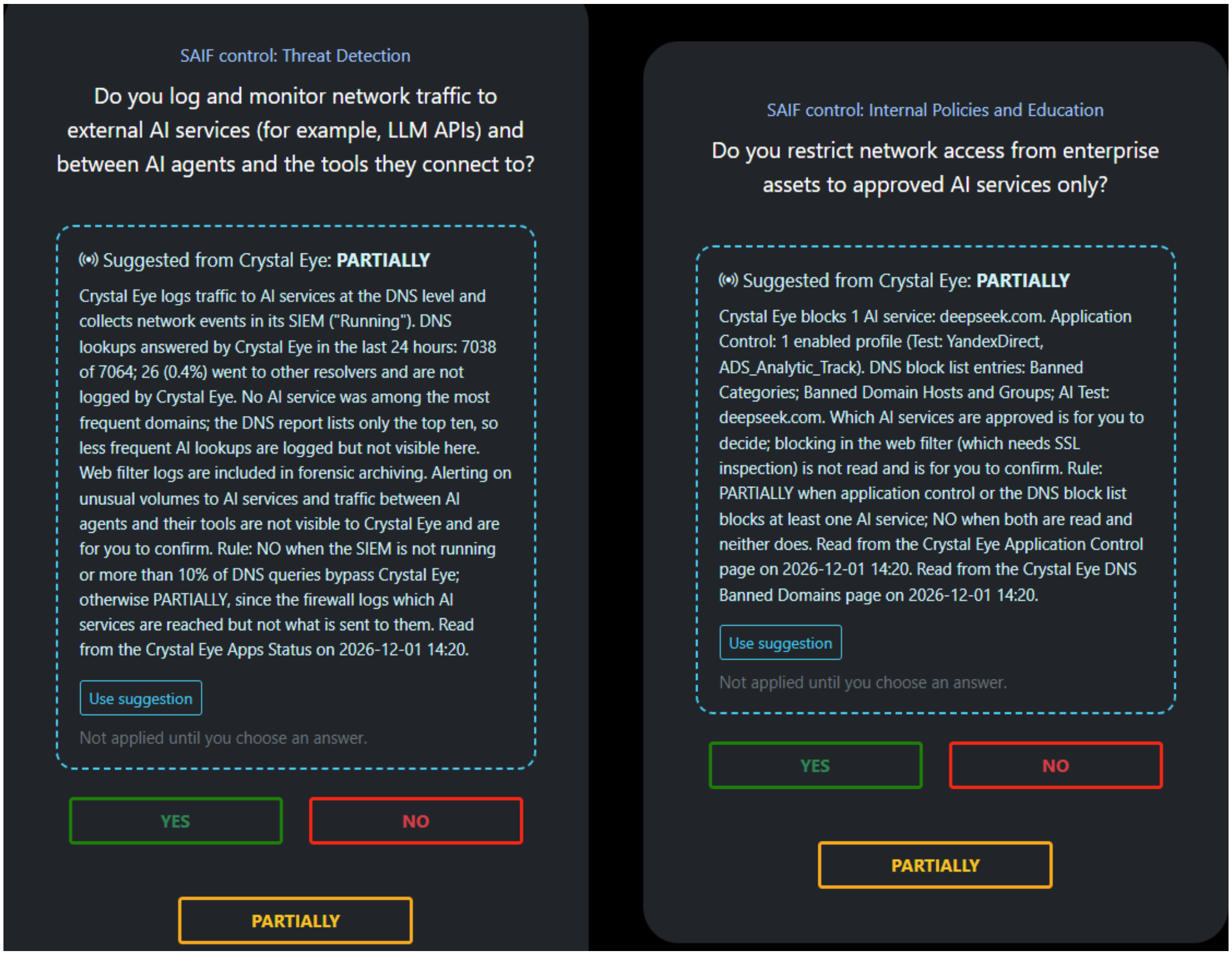

**Figure 18.** Both controls of the SAIF Sensitive Data Disclosure risk for the network, each with a suggestion from firewall evidence: logging and monitoring traffic to AI services (R21) and restricting access to approved AI services (R20), both Partially.

### 7.5.13 R22: Protection and isolation of recovery data (CIS 11.3, 11.4)

Rule R22 reuses evidence already collected for R17 and R19 to answer the remaining two IG1 safeguards on data recovery. All forensic archives were unencrypted compressed files kept on the firewall itself, and the backup service had no external storage. R22 suggested Partially for 11.3, since the archives are protected only by the firewall's access control, and No for 11.4, since no recovery data is kept apart from the device it would be needed to restore (Figure 19). With R17, R19 and R22 every IG1 safeguard on data recovery now carries a suggestion; a rule written for one safeguard often supplies evidence for its neighbours.

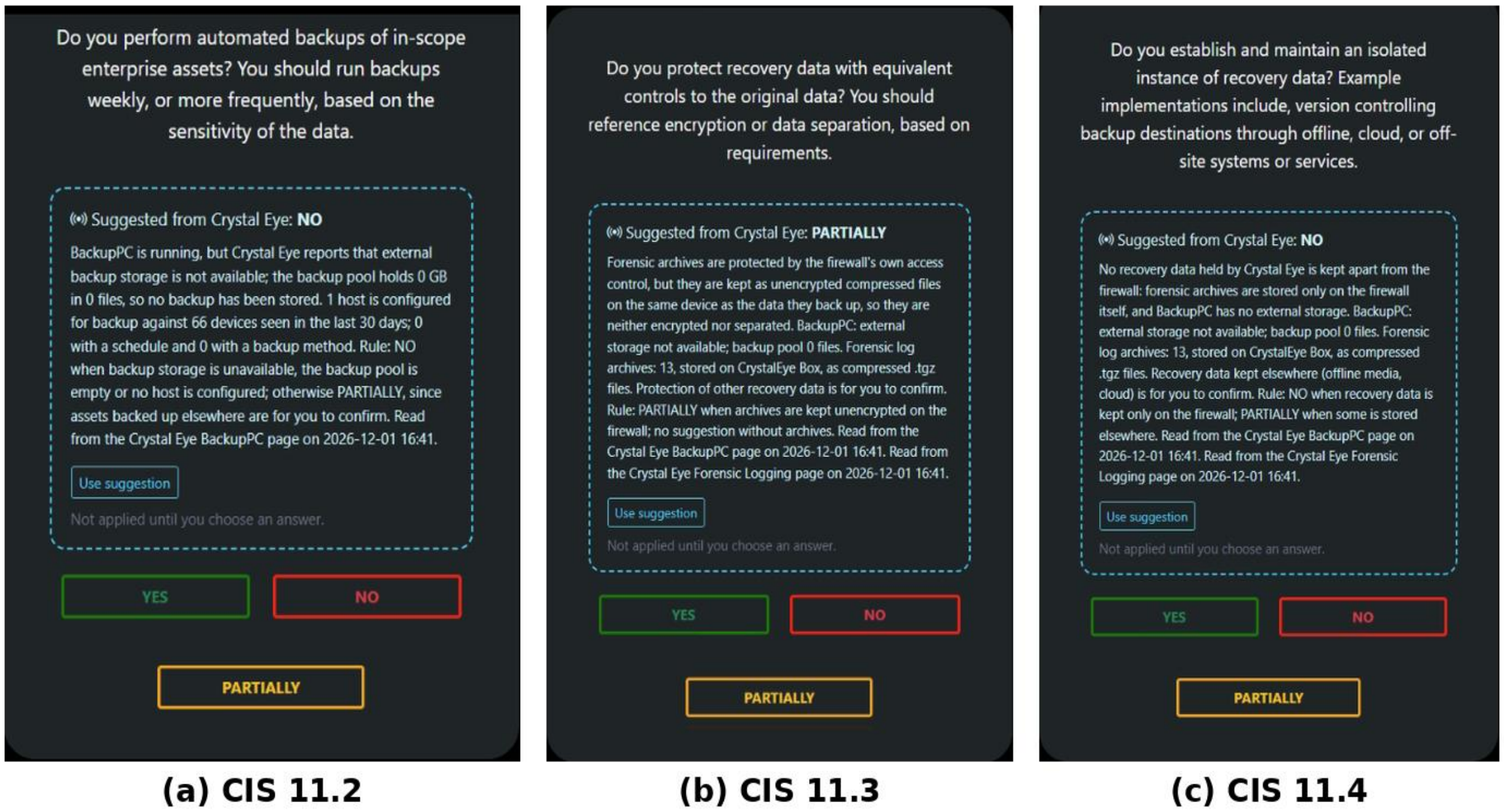

**Figure 19.** Data recovery, all three IG1 safeguards with suggestions from firewall evidence: (a) CIS 11.2 automated backups, No; (b) CIS 11.3 protected recovery data, Partially; (c) CIS 11.4 isolated recovery data, No. The 30-day device count in (a) is 66, not 15 as in the earlier figures, because the firewall had recorded 49 previously unseen devices on its upstream network (O22).

### 7.5.14 R23: Multifactor authentication (CIS 6.4, 6.5)

Rule R23 answers the two IG1 safeguards on multifactor authentication, 6.4 and 6.5, from all three remote access paths of the firewall: SSL VPN servers, WireGuard tunnels and IPSec connections. For each path it reads whether multifactor authentication or a client certificate is required and whether an administrator account can use it, a review that by hand means opening every VPN configuration and its user list. On the evaluation network the SSL VPN required a client certificate besides the password, WireGuard authenticates devices by their key pair, and no IPSec connection was configured; R23 suggested Partially for 6.4 and, in its first version, No for 6.5 (Figure 20). The rule was first written for the SSL VPN alone; the administrator pointed out that WireGuard is the newer remote access method on this firewall, and the rule was extended to every path, since collecting from one path where several exist would misstate the answer.

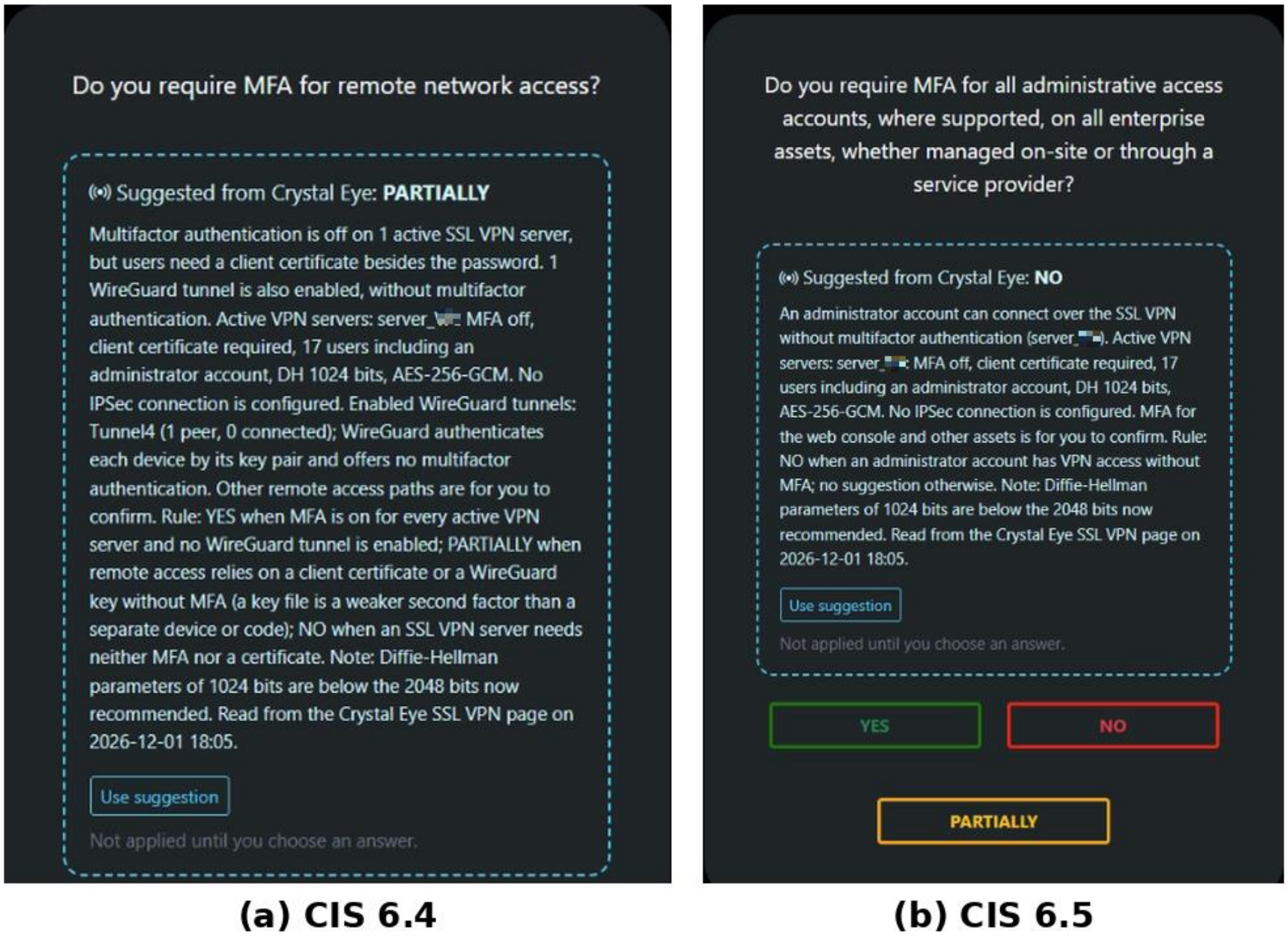

**Figure 20.** Multifactor authentication, from the SSL VPN, WireGuard and IPSec configuration: (a) CIS 6.4, Partially; (b) CIS 6.5, No, in the first version of R23, because the administrator account has VPN access without multifactor authentication. An identifying server name is pixelated.

### 7.5.15 R24: Vulnerability management (CIS 7.1)

The firewall's vulnerability scanner was also tested as a source of per-device evidence, in particular for AI services listening on the network. Its scans cover only hosts that were active for some time before a scan starts, a scan of a single host took about two hours, and its detailed reports are kept in the vendor's cloud dashboard rather than on the firewall. On the forensic workstation a local model server listened only on the loopback interface, where no network scan can see it. Open ports, services and vulnerabilities per device are therefore not evidence the firewall itself supplies, and local AI remains a question for the person who knows the device (O21).

What the scanner does supply is evidence of whether scanning is practised. Rule R24 reads the scan schedules and the scan log and answers 7.1 with at most Partially, since a firewall cannot show whether the process is documented. It found a successful recent scan but no scan scheduled to recur, and suggested Partially (Figure 21). Because the firewall overwrites its scan log at every run, the middleware keeps every log line it has read, so that the record of past scans the answer needs is preserved.

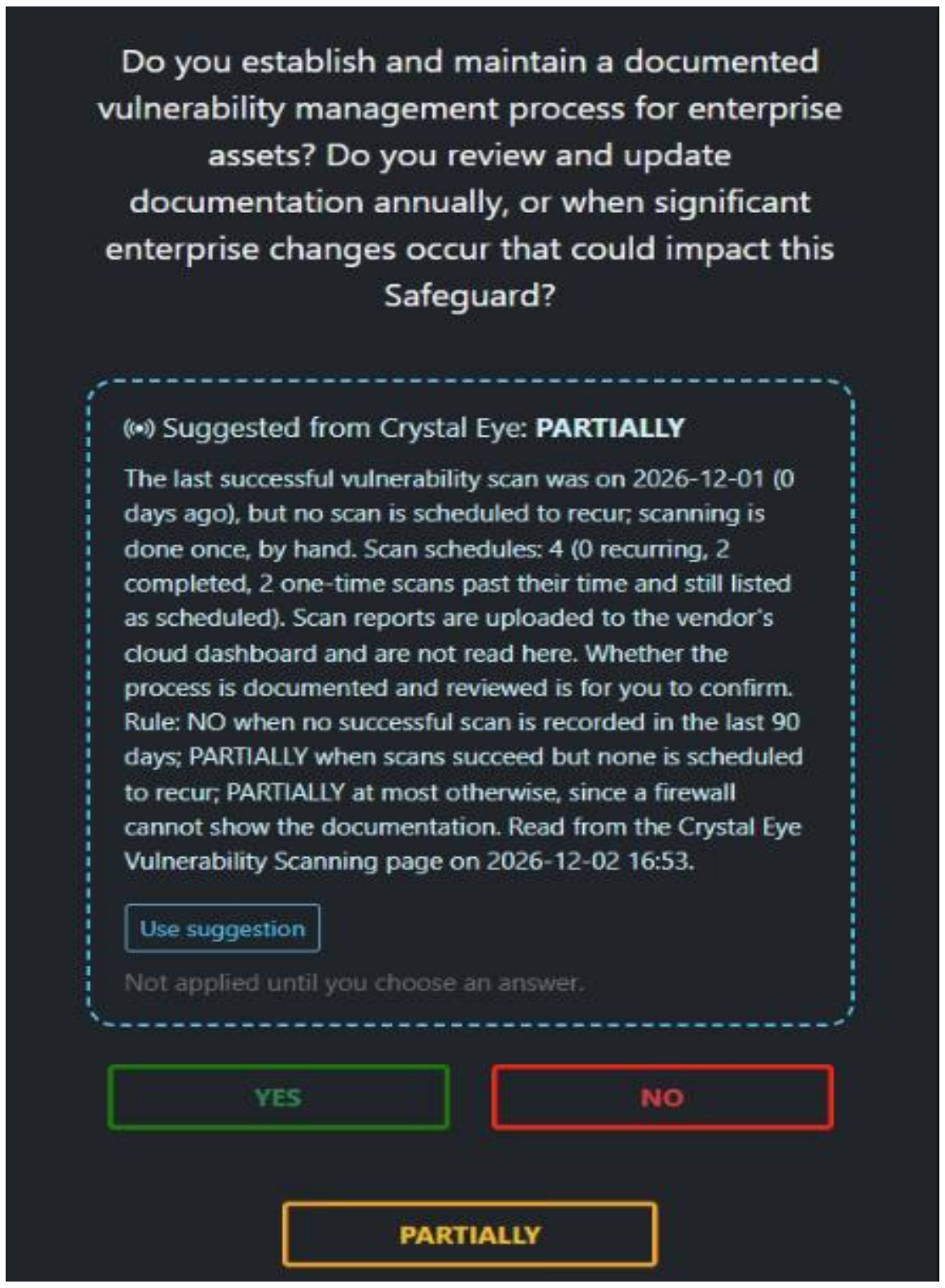

**Figure 21.** Vulnerability management: for CIS 7.1 the suggestion is Partially, because scans succeed but none is scheduled to recur, and documentation is not visible to the firewall.

### 7.5.16 R25: Account inventory and dormant accounts (CIS 5.1, 5.3)

Rule R25 answers two account management safeguards, 5.1 and 5.3, from the VPN user lists, which record for each account whether it holds a client certificate. The firewall records no time of last connection, so the 45-day inactivity of 5.3 cannot be measured; what can be measured is which accounts are able to connect. Of 17 accounts on the active server, 3 held a certificate and 10 had generic or test names, 2 of which held a valid certificate. R25 suggested No for 5.3 and Partially for 5.1 (Figure 22). The same field refined rule R23: the administrator account was listed without multifactor authentication but held no certificate, which the server requires, so it could not connect, and the suggestion for 6.5 changed from No to Partially, with the warning that issuing a certificate would open administrative remote access without MFA. Reading whether an account can be used, not only whether it exists, made the answer more accurate.

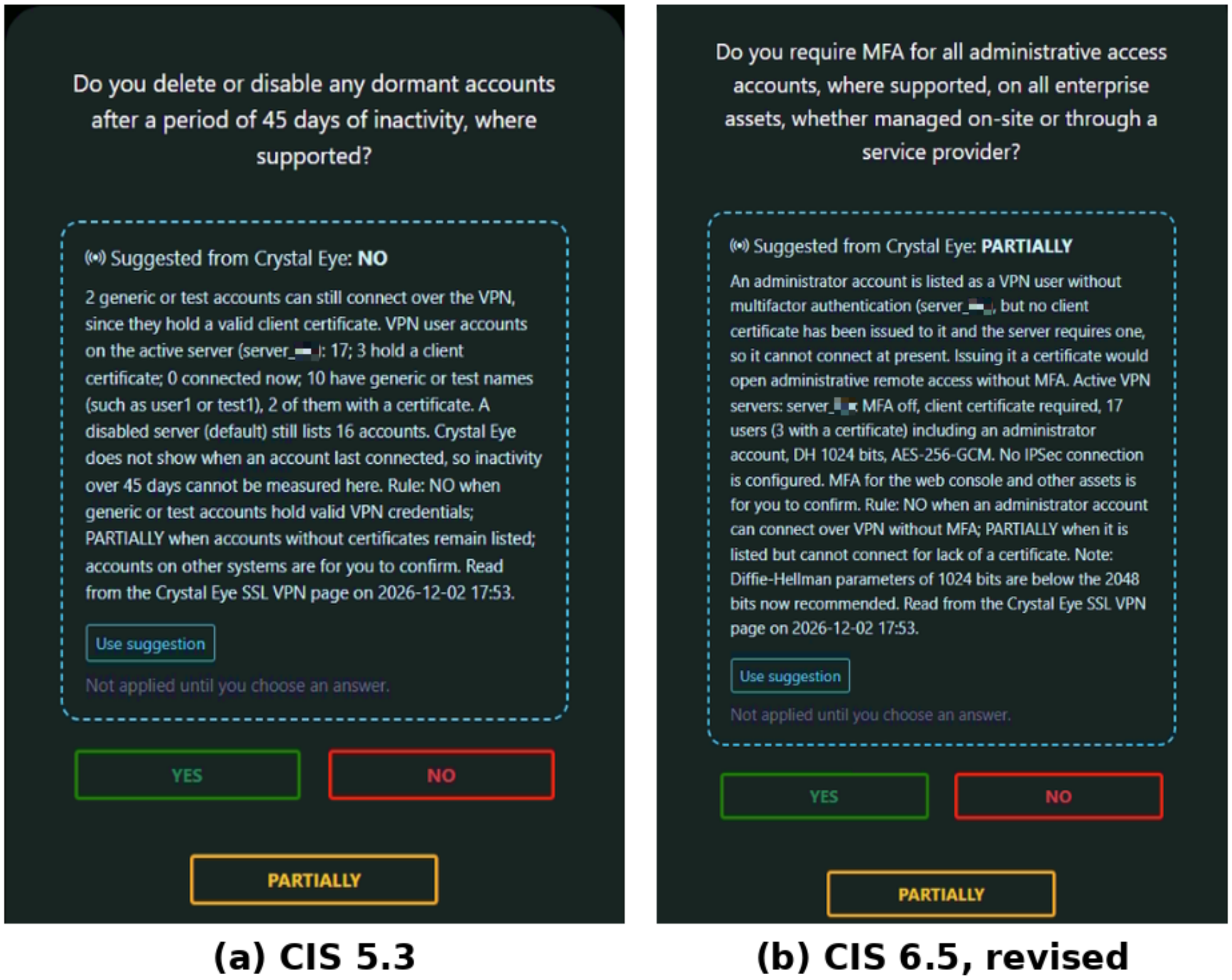

**Figure 22.** Accounts: (a) CIS 5.3, No, because two generic or test accounts hold valid VPN certificates; (b) CIS 6.5 after revising R23, Partially, because the administrator account is listed without MFA but has no certificate to connect with. An identifying server name is pixelated.

### 7.5.17 R26: Incident handling personnel (CIS 17.1)

Rule R26 is the last rule that the firewall's own data supports. Intrusion detection and antivirus alerts were escalated to the vendor's incident response service, a third-party provider; web filter, DNS and data loss alerts were not. R26 suggested Partially for 17.1, since the safeguard also requires a named internal person to oversee the provider. With R26 the rules reach every IG1 safeguard on which the firewall holds evidence; the remaining safeguards concern endpoints, documentation, training and service providers, and stay with the risk auditor.

## 7.6 What the evidence rules automate

Table 9 summarises what the twenty-six rules automate. Together they give a suggestion for 27 of the 103 assessment items: 20 of the 56 IG1 safeguards, the AI applicability question on five of the six asset types, and two SAIF controls. For each of these items the risk auditor receives a suggested answer, the evidence behind it and the time it was read, instead of collecting the evidence by hand; the remaining items concern endpoints, documents, training and service providers, and stay with the person (Table 3).

Through the alignment described in Section 5.6, the same evidence also supports the corresponding Annex A controls of ISO/IEC 27001:2022 and ISO/IEC 42001, as the last column shows.

**Table 9.** What each evidence rule automates for the risk auditor, and the Annex A controls of ISO/IEC 27001:2022 and ISO/IEC 42001 that the same evidence supports. ISO/IEC 27001 references follow the CIS v8.1 mapping (CIS, 2024b); ISO/IEC 42001 references are the author's mapping.

| Rule | Control answered | Evidence the risk auditor no longer collects by hand | ISO/IEC 27001:2022 / ISO/IEC 42001 (Annex A) |
| --- | --- | --- | --- |
| R1 | CIS 1.1 Asset inventory | Devices with asset type and last-seen time; share of records not seen for six months | 27001: A.5.9 |
| R2 | CIS 1.2 Unauthorised assets | Devices seen in 30 days without asset type or mapping | 27001: A.5.9 |
| R3 | CIS 9.2 DNS filtering | Share of queries bypassing the filtering resolver; age of the block list | 27001: A.8.23 |
| R4 | CIS 2.3 Unauthorised software | Lookups of domains of potentially unwanted software | 27001: A.8.19 |
| R5 | AI applicability, Devices | Devices whose vendor and model ship on-device AI | 42001: A.4.2 |
| R6–R9 | AI applicability, Network, Software, Users, Documentation | Lookups of AI service domains | 42001: A.4.2 |
| R10, R18 | CIS 12.1 Network infrastructure up to date | Up-to-date state of applications; running release; package update history | 27001: A.8.8 |
| R11 | CIS 10.1 Anti-malware deployed | State of the gateway antivirus | 27001: A.8.7 |
| R12 | CIS 8.2 Collect audit logs | State of SIEM and logging services; log sources archived | 27001: A.8.15 |
| R13, R17 | CIS 11.2 Automated backups | State of the backup service; storage, hosts, schedule and pool size | 27001: A.8.13 |
| R14 | CIS 10.2 Anti-malware signature updates | Update interval, engine state and dates of signature updates | 27001: A.8.7 |
| R15 | CIS 4.7 Manage default accounts | Whether root can log in over SSH | 27001: A.8.2 |

| Rule | Control answered | Evidence the risk auditor no longer collects by hand | ISO/IEC 27001:2022 / ISO/IEC 42001 (Annex A) |
| --- | --- | --- | --- |
| R16 | CIS 4.6 Securely manage assets | Administration protocol; SSH port, password and root login | 27001: A.8.9 |
| R19 | CIS 8.3 Audit log storage | Dates and locations of log archives; archive jobs | 27001: A.8.15 |
| R20 | SAIF: restrict access to approved AI services | AI protocols and domains blocked by the firewall | 27001: A.8.23; 42001: A.9.2, A.10.3 |
| R21 | SAIF: log and monitor traffic to AI services | SIEM state; share of DNS queries logged; AI lookups | 27001: A.8.15, A.8.16; 42001: A.6.2.6 |
| R22 | CIS 11.3, 11.4 Recovery data | Form and location of archives; external backup storage | 27001: A.8.13, A.8.24 |
| R23 | CIS 6.4, 6.5 Multifactor authentication | MFA or certificate on every remote access path; administrator accounts | 27001: A.8.5 |
| R24 | CIS 7.1 Vulnerability management | Scan schedules and scan log | 27001: A.8.8 |
| R25 | CIS 5.1, 5.3 Accounts | VPN accounts, certificates and generic names | 27001: A.5.16, A.5.18 |
| R26 | CIS 17.1 Incident handling personnel | Alert types escalated to a provider | 27001: A.5.24 |

## 7.7 Observations

The evaluation produced twenty-two observations. Each is reported with its consequence and, where one was made, the design response.

**O1. A device list is a snapshot, not an inventory.** The active-device list made the inventory rise and fall with the working day. An untagged device switched off during an assessment would have disappeared from both inventory rules and turned a No into a Yes, which is false assurance in the most dangerous direction. Response: a 30-day inventory based on the firewall's last-seen times, independent of which list or view an administrator last used.

**O2. Two systems of record disagree.** Before the firewall's own device tags were read, asset types entered in the application and in the firewall differed for several devices. Response: the firewall's tags are read and take precedence.

**O3. Tagged is not reviewed.** Every recorded device carried an asset type, yet 71% of them had not been seen for more than six months. CIS 1.1 asks for an inventory that is reviewed at least every six months. The tagging measure alone suggested Yes; the review measure turned the suggestion to No. A questionnaire answer would most likely have been Yes.

**O4. Unknown devices appear without being staged.** The firewall saw 14 devices in the last 30 days against 12 on the ground-truth list. The two extra devices were Android devices, unmapped but tagged, because the administrator had tagged historic records as well. Rule R2 therefore did not flag them. A tag that is not tied to a review of the device weakens what a tag means; a stricter R2 would require a device to be mapped, or record who tagged it and when.

**O5. Network identity is unstable.** Twenty-three of the 78 records use randomised MAC addresses, and one smartphone appears twice under two MAC addresses with the same last-seen second, as reported for MAC randomisation in general (Martin et al., 2017). Counts in a network inventory are therefore upper bounds. Response: identity annotations shown with the evidence but not scored.

**O6. Some devices bypass the filtering resolver.** About 0.1% of DNS queries went directly to three public resolvers, which points to devices with hard-coded DNS settings. The share is small, but CIS 9.2 asks for filtering on all end-user devices. The rule measures coverage; whether the firewall actually blocks malicious domains remains the risk auditor's judgement.

**O7. Unwanted software is active.** A domain of software commonly classed as potentially unwanted was looked up 280 times in 24 hours. Without a documented exception, CIS 2.3 is not met.

**O8. The AI part exposes risk that the CIS part does not show.** On both assessed endpoints the worst AI coefficient (Very High) exceeded the worst CIS coefficient (Medium at most), as reported in Section 7.3.

**O9. The applicability gate conflates vendor AI with organisational models.** The smartphone's models are supplied, signed and updated by its vendor; a Model Exfiltration score of 10 reflects controls that the organisation could not apply, and a theft would harm the vendor. Proposed refinement: a two-level gate that asks whether AI runs on the asset and, separately, whether the organisation stores its own models there.

**O10. Questions that do not fit the device type change the result.** The server-firewall question of CIS 4 does not apply to end-user devices, but the instrument has no per-question Not applicable answer. Answered No for the smartphone and Yes for the desktop, it moved the smartphone's CIS 4 coefficient from 3.75 (Low) to 6.25 (Medium). For the rest of the evaluation, inapplicable questions are answered Yes; a per-question Not applicable option driven by the device type is proposed. Block size and equal weights have a similar effect: a single Partially answer makes the one-question DNS block Medium, while an enabled autorun leaves the three-question malware block Low.

O11. Evidence depends on an administrator's presence. The collector reads only during an administrator's session, which left gaps in the collection. Collection inside the platform would remove them.

**O12. Evidence about the firewall's own controls stops at the gateway.** Antivirus and log collection on the firewall cover the traffic that crosses it, not the assets behind it. The rules therefore suggest Partially, and the endpoint share of the safeguard stays with the risk auditor (Section 7.5).

**O13. The firewall's state is not stable within a day.** The device-mapping module changed state twice in half an hour while its data remained available. Recording each change as an event lets an assessment be traced to the state of the firewall at the time its suggestions were made.

**O14. Results answer the question that settings cannot.** For several safeguards the question is whether a control produces its result, such as current signatures or stored backups. Reading the result, the date of the newest update or the size of the backup pool, let rules answer these questions from evidence, where a setting or a running service would only have shown that the control was intended. Response: rules read results wherever the firewall records them (Section 5.2).

**O15. The source of the evidence is itself an asset in scope.** The firewall that supplies the evidence is also assessed by it, for instance for secure management (4.6, 4.7). An evidence-based assessment has to apply its rules to its own sensor first; a weakly managed sensor weakens every suggestion built on it.

**O16. Evidence of effect confirms as well as refutes.** On the same firewall, rules that read the result of a control suggested No for anti-malware updates and backups, and Yes for system updates, whose history showed regular package updates. The rules are not biased towards No: they report what the evidence shows, and a control that works is confirmed with the same kind of evidence that exposes one that does not.

**O17. Telemetry exposes risks that IG1 does not ask about.** The firewall's wireless access point used a mixed WPA2/WPA Personal mode, which still admits the legacy WPA protocol, and one shared passphrase. No IG1 safeguard covers wireless encryption; it falls under safeguards 12.6 and 3.10 of Implementation Group 2. No rule was written for it, because attaching the finding to an unrelated IG1 question would distort the model. An evidence source can therefore show where the scope of an assessment, rather than its answers, is the limitation.

**O18. Evidence closes the loop between finding and correction.** When the evidence showed that intrusion detection logs were not archived, the administrator corrected the setting, and the next read confirmed the correction and recorded it with its time. The same read showed that the correction did not touch the larger problem, archiving that had stopped; once that was corrected as well, the suggestion for 8.3 moved from No to Partially, and the evidence named what was still missing, a copy outside the firewall. Read repeatedly, telemetry turns an assessment from a snapshot into a record of what was found, what was changed and what remains.

**O19. The gateway cannot yet name AI services.** The SAIF control that restricts access to approved AI services assumes that the gateway can recognise them. The firewall's application control recognised messaging, streaming and VPN applications, but a search of its protocol list for AI services, including "AI" and "GPT", found none; the only matches were names that happen to contain the letters. Blocking unapproved AI services on this gateway therefore depends on domain-based controls, the web filter or the DNS block list, which the assessment has to read instead. AI security controls can outrun the classification capabilities of the security products that are expected to enforce them.

**O20. Collection is limited to named fields.** Evidence collection from undocumented interfaces must be designed by allow-list. The data responses of administration pages can carry more fields than the page displays, including configuration that an assessment does not need. The collector therefore reads named fields only; anything not on its list is neither read nor sent, rather than being filtered out after reading by what looks sensitive.

**O21. A network sensor cannot see local AI, and its scanner reports elsewhere.** A local model server bound to the loopback interface is invisible to any network scan, and the firewall's scanner covered only hosts switched on in the two hours before it ran and sent its results to the vendor's cloud. Evidence of AI on a device, and of vulnerabilities on any device, must come from the endpoint or from the person, which supports keeping the AI applicability question with the risk auditor.

**O22. A default tag looks like an assessment.** Devices the firewall discovered on its own were given its default asset tag, so a measure based on the share of tagged devices counted 49 devices no person had reviewed. Rules must distinguish a tag set by a person from one set by the product, which the firewall's data does not record; tag provenance is therefore needed in the platform.

## 7.8 Threats to validity

**Internal validity.** The administrator who built the system also performed the assisted assessments, which may favour the suggestions. Every suggestion is stored with its evidence and time so that it can be checked, but an independent expert assessment, for which the prototype's blind mode was built, has not yet been made. The rules were revised and extended during the evaluation; evidence before and after each change is reported separately. External validity. One site, one firewall product and twenty-six rules limit generalisation; the evaluation shows how the method behaves on a real laboratory network, not its accuracy across sites, and its results describe this case, not a population. Construct validity. DNS aggregates limited to the ten most frequent domains understate rare services, so the absence of an AI applicability suggestion is not evidence that AI is absent.

# 8 Design principles

The evaluation changed the artefact in ways a laboratory test had not, and the changes point to principles that hold beyond one firewall product. Table 10 states seven principles following Gregor et al. (2020). DP1 to DP3 encode the initial design choices. DP4 to DP7 took their final form during the evaluation, where the naive design gave a wrong or misleading answer, and are reflected in the rule constraints of Section 5.2. They are therefore the least obvious and the most useful to others who build evidence-assisted assessments.

**Table 10.** Design principles for evidence-assisted, standards-based risk assessment.

| Principle | Aim and context | Mechanism | Rationale | Evidence from the evaluation |
| --- | --- | --- | --- | --- |
| DP1 Place AI inside existing assets | To assess AI risk in organisations that already assess assets against a control baseline | Add AI risks to each existing asset type behind one applicability gate, scored on the same scale | AI runs inside ordinary assets; a separate inventory duplicates work and misses embedded AI | AI risk Very High on two endpoints where CIS risk was Medium at most (Table 7, O8); the gate must separate vendor AI from organisational models (O9) |

| Principle | Aim and context | Mechanism | Rationale | Evidence from the evaluation |
| --- | --- | --- | --- | --- |
| DP2 Record where every answer's evidence comes from | To let risk auditors and auditors tell a confirmed gap from missing data | Classify each item by evidence source; store each answer with its provenance and evidence | Coverage depends on the sensors deployed; an answer without its source cannot be audited | All 103 items classified (Table 3); every confirmation and override recorded with its evidence |
| DP3 Let rules suggest and a person decide | To use automation without automation bias or risk underestimation | Deterministic, checkable thresholds produce suggestions; no pre-selection, no bulk accept; nothing scored before a decision | People over-trust automated answers; language models under-rate risk | Every suggestion was confirmed or overridden one by one; R19 and R20 moved from No to Partially only after a human change and a new read (O18) |
| DP4 Claim only what presence evidence supports | To avoid false assurance when a sensor sees part of the picture | Presence evidence may suggest Yes; its absence produces no suggestion, never No | Silence of a sensor is not evidence that the risk is absent | No AI domain among the most frequent domains yielded no suggestion; a local model on loopback was invisible to the network (O21) |
| DP5 Bound each sensor to its share of a control | To keep a gateway's evidence from answering for the whole enterprise | Rules for controls that apply to every asset stop at Partially and name what the risk auditor must confirm | A gateway sees the network path, not the asset, and cannot name what its product cannot classify | R11, R12, R20 and R21 suggested Partially; the gateway's application control could not name any AI service (O12, O19) |
| DP6 Accumulate evidence over time and record its provenance | To keep evidence independent of the sensor's momentary view and of product defaults | Build inventories over a time window from the sensor's own last-seen times; keep logs the sensor overwrites; record who set each label | A sensor's current view and its default labels can masquerade as an assessed state | A snapshot inventory would have turned a No into a Yes (O1); 71% of tagged records were unreviewed (O3); 49 devices carried a default tag (O22) |

| Principle | Aim and context | Mechanism | Rationale | Evidence from the evaluation |
| --- | --- | --- | --- | --- |
| DP7 Read the effect of a control, not only its setting | To avoid answering from configuration when a control runs without producing its result | Where the sensor records a control's result (newest update, backup content, newest archive), the rule reads it and reports it as evidence | A configured and running control is a claim; its result is the evidence | Reading results let rules answer 10.2, 11.2, 8.3, 9.2 and 12.1 from evidence of effect, confirming a working control as well as reporting one that is not (Table 9, O14, O16) |

DP4 to DP7 share one lesson: evidence from a sensor answers a narrower question than the assessment asks, and the design has to make that gap visible rather than fill it. DP7 adds that the narrower question should still be the deepest one the sensor can answer, namely whether the control produced its result. Each principle is a hypothesis for the summative episode, which can test it by comparing assisted and unassisted assessments at several sites.

# 9 Discussion

## 9.1 Implications for practice

The evaluation shows that the firewall already holds evidence for a substantial part of an IG1 assessment. Twenty-six rules gave a suggestion with evidence for 27 of the 103 items, including questions that take the longest to answer by hand: whether the inventory is reviewed, whether DNS filtering covers all devices and is current, whether anti-malware, backups, logging and updates work, how remote and administrative access are authenticated, and whether access to AI services is restricted and monitored (Table 9). The rules also surfaced findings that an administrator answering from memory would most likely have reported as compliant, such as records unseen for up to two and a half years, resolver bypass and active unwanted software (O3, O6, O7). Each finding came with its evidence, so the person deciding could check it rather than trust it. For small organisations, which IG1 targets, this changes assessment from an annual recollection to a repeatable reading of evidence.

The integration lessons (Section 6.4) matter as much as the rules. Evidence read from an interface built for a screen inherits that screen's filters, and the meaning of a field cannot be inferred from its name. A telemetry-assisted assessment therefore needs supported interfaces with documented semantics, or the evidence silently changes with a view selector.

**For compliance.** Because the IG1 safeguards map to ISO/IEC 27001:2022 and the SAIF controls to ISO/IEC 42001 (Section 5.6, Table 9), the evidence gathered for the risk assessment can be reused when an organisation prepares for or maintains either certification. A small organisation can thus work towards both management systems from one assessment, with the control evidence already collected, time-stamped and linked to the person who accepted each answer.

### 9.2 Implications for standards and research

- **AI as an attribute, with two values.** CIS v8.1 has no safeguard specific to AI, yet every SAIF risk could be placed in one of its six asset classes. An "AI in use" attribute per asset would let control baselines absorb AI without a new inventory, but O9 shows that the attribute needs two values, vendor-supplied AI and organisation-owned models, because they call for different controls.
- **Asset-level mapping for AI frameworks.** SAIF maps risks to controls and roles but not to asset types. Table 2 is such a crosswalk; publishing one with the framework would remove the largest manual step in using it.
- **Published crosswalks to management-system standards.** CIS maintains an official mapping of its safeguards to ISO/IEC 27001:2022, but SAIF has none to ISO/IEC 42001. A published crosswalk would let evidence-assisted AI assessments feed AI management systems without an organisation-specific mapping such as the one in Table 9.
- **The asset as the unit of assessment.** CIS v8.1 maps every safeguard to an asset class, and assessments could be usually answered on asset-type basis. Assessing an individual asset against the questions of its asset type(s) where it belongs shows which asset is weak, not only how a type performs on average (Section 6.3, Table 7). Doing so well requires standards to state applicability more finely than the asset class, for example which safeguards apply to end-user devices, since a question that does not fit a device distorts its coefficient (O10).
- **AI service categories in enforcement products.** SAIF's restriction control presumes that gateways can name AI services (O19). Product categories for AI services, and a way for an assessment to read them, would make the control enforceable and its evidence readable.
- **Evidence source, depth and time window per safeguard.** The tier classification (Table 3) could be published as part of a standard: for each safeguard, the evidence that should support the answer. The evaluation adds two dimensions. The first is depth: a safeguard's measures could name the effect evidence that shows the control works, for instance the maximum age of the newest signature set, since a setting alone does not show that a control produces its result (O14). The second is time: inventory evidence from a network sensor is valid only when accumulated over a period, because the sensor's view can be limited to devices that are switched on (O1). Machine-readable assessment formats such as OSCAL (NIST, n.d.) could carry the expected evidence source and the answer's provenance.
- **Recorded human oversight.** The provenance label is a simple, auditable record of human oversight, of the kind the EU AI Act requires for high-risk AI systems (European Union, 2024) and ISO/IEC 42001 expects (ISO & IEC, 2023b).

### 9.3 Limitations

**Coefficient, not risk.** The block coefficient measures missing controls, not likelihood or impact; two blocks with the same coefficient can carry very different business risk. **Equal weights and block size.** Every question in a block weighs the same, and single-question blocks jump between levels (O10). **Worst-case aggregation.** Taking the maximum across asset types is conservative and can overstate a risk exposed on one minor asset. **Applicability.** The instrument applies questions per asset type, not per device type, and treats vendor and organisational AI alike (O9, O10). **Visibility.** A firewall sees the network, not the inside of hosts, and the DNS evidence is limited to the most frequent domains (O21). **Thresholds.** The rule thresholds, such as seven days for signatures or 45 days for archives, are defaults set by the author and only partly calibrated by the evaluation. **Formative evaluation.** One site, administered by the author, supports the design and the principles but not claims of accuracy. **No independent risk auditor yet.** The suggestions have not been compared with an independent expert's answers. **Compliance mapping.** The ISO/IEC 42001 references are the author's mapping, not an official crosswalk, and evidence for Annex A controls supports but does not by itself demonstrate conformity with either standard. **Vendor dependency.** The collector reads undocumented interfaces of one product; the method itself is vendor-neutral, and any platform with asset discovery and DNS visibility can feed it.

## 10 Conclusion

This research presents a working prototype for assessing cyber and AI risks, utilizing firewall telemetry data to automatically provide suggestions to the risk auditor, following a "human-in-the-loop" approach. It builds upon previous work (Jakimoski, 2023), where an asset-type application tool (based on questionnaires for the appropriate security controls), after getting the responses manually on each question answered by the risk auditor—automatically generates cyber risks with appropriate levels from Insignificant to Very High. The risk levels are determined by the extent to which security controls are implemented, in accordance with the CIS v8.1 IG1 standard. In this study, AI risks from the Google’s SAIF platform have been incorporated into the six asset types already defined in the tool; these risks are generated based on a preliminary question that determines whether AI assets are present within the category being assessed. This enables an integrated audit of all cyber and AI risks potentially present within the organization under evaluation.

Furthermore, a key contribution of this work lies in the integration of telemetry data from the CE20 firewall—designed for small businesses—with the corresponding questions in the upgraded risk assessment tool. Twenty-six "evidence rules" were created to map the available firewall telemetry data to the requirements addressed by the questions in the risk assessment tool. This accelerates the process of answering questions related to security controls for specific asset types, as the auditor is provided with a suggested response (Yes, No, or Partially), accompanied by evidence derived from telemetry data relevant to that control. The working prototype was first demonstrated in a laboratory and then evaluated on a laboratory network in active use for teaching, which proved that this design works successfully.

So, to conclude: the first benefit of this approach is that AI risk assessment does not need a separate inventory or a separate tool (RQ1). 15 SAIF risks are placed inside the six CIS asset types, gated by one applicability question per asset type. This approach extends a familiar IG1 assessment, the baseline intended for small and medium-sized organisations, with 40 AI questions on the same scale. Second benefit is that the telemetry that a firewall already holds can support a substantial part of the answers (RQ2). On a live laboratory network, twenty-six evidence rules exposed gaps that an assessment from memory would most likely have missed: a stale inventory, resolver bypass, unwanted software, no restriction on AI services, Very High AI risk on ordinary endpoints where the CIS part found Medium at most, and four of six controls whose configuration overstated what they actually achieved. The evaluation also showed where such evidence stops, and the design makes that boundary visible instead of filling it: rules suggest, a person decides, and every answer records its source.

Beyond the prototype, the study contributes seven design principles for evidence-assisted assessment: place AI inside existing assets, record the source of every answer, let rules suggest and a person decide, claim only what presence evidence supports, bound each sensor to its share, accumulate evidence over time with its provenance, and read the effect of a control rather than only its setting. Together they show that standards-based risk assessment can move from an annual recollection to a repeatable reading of evidence, while accountability stays with a person.

Future work could include implementation of cyber and AI risk auditing using the CE20 firewall and the prototype with 10 to 15 organisations. Then, another dimension of future work could be implementation of the prototype design inside the Crystal Eye Firewall and upgrading the ongoing risk auditing tool of the firewall using the prototype’s benefits.

## Declarations

**CRediT authorship contribution statement.** Kire Jakimoski: Conceptualization, Methodology, Software, Investigation, Data curation, Formal analysis, Project administration, Resources, Validation, Visualization, Writing – original draft, Writing – review & editing.

**Declaration of competing interest.** The author is Head of Compliance at Red Piranha Limited, the vendor of the firewall used in this study, and developed the appliance's questionnaire-based risk auditing module. The vendor did not fund the study and had no role in its design, analysis or the decision to publish.

**Ethics.** No personal data were collected, and users of the network were informed.

**Data availability.** The evaluation collected device metadata, aggregated DNS statistics and firewall settings from a laboratory network, also used for teaching, on test computers; usernames and the browsing domains of users were not collected beyond the two watch lists described in Section 5.5. The dataset cannot be shared because it describes the security posture of a live laboratory network; the rules and an anonymised event log are available on request.

**Funding.** This research did not receive any specific grant from funding agencies in the public, commercial, or not-for-profit sectors.

## Declaration of generative AI and AI-assisted technologies in the manuscript preparation process

During the preparation of this work the author used Claude (Anthropic), between October and December 2026, to draft and edit parts of the text, to write parts of the prototype's code to the author's specifications, and to prepare the diagrams in Figures 1 and 2 and arrange screenshot panels. Generative AI was not used to produce, alter or analyse data: all evidence comes from the firewall, every suggestion comes from deterministic rules checked by the author, every answer in the assessments was chosen by a person, and the screenshots are unaltered apart from cropping and the pixelation of identifying details stated in the captions. The research idea, the underlying risk auditing tool, the integration approach and the evaluation are the author's own, and the author directed and verified all AI-assisted work. After using this tool, the author reviewed and edited the content as needed, verified all cited sources, and takes full responsibility for the content of the published article.